\documentclass{interact}
\usepackage{epstopdf}
\usepackage[caption=false]{subfig}
\usepackage{color}
\usepackage{multirow}
\usepackage[numbers,sort&compress]{natbib}
\usepackage{enumitem}   
\usepackage{mathtools}
\usepackage{amssymb}
\usepackage{color}
\usepackage{bm}
\usepackage{bbm}
\usepackage{amsmath} 
\usepackage{url}
\usepackage{graphicx}
\usepackage{stfloats}
\usepackage{algorithm}
\usepackage{algpseudocode}
\usepackage{appendix}
\usepackage{amsfonts}
\usepackage{amsthm}
\usepackage{array}
\usepackage{arydshln}
\usepackage{hyperref}
\usepackage{pdflscape}
\bibpunct[, ]{[}{]}{,}{n}{,}{,}

\makeatletter
\def\NAT@def@citea{\def\@citea{\NAT@separator}}
\makeatother
\theoremstyle{plain}
\newtheorem{theorem}{Theorem}[section]

\newtheorem{proposition}[theorem]{Proposition}
\theoremstyle{definition}
\newtheorem{definition}[theorem]{Definition}

\theoremstyle{remark}

\begin{document}
\articletype{ARTICLE TEMPLATE}
\title{Approximating High-dimensional Gaussian Probabilities: A Variable Reduction Approach}
\author{
\name{Mahdi Teimouri \textsuperscript{*}\thanks{Corresponding author: Mahdi Teimouri. Email: mahdiba2001@gmail.com}}
\affil{\textsuperscript{*}Department of Statistics, Faculty of Science and Engineering, Shahid Fallahi St., Gonbad Kavous University, Gonbad Kavous, Iran. Email: mahdiba2001@gmail.com}}
\maketitle
\begin{abstract}
The Monte Carlo approximation of the rectangular probability (RP) associated with the $p$-dimensional Gaussian scale mixture (GSM) model is considered. The region of integration reduces to a subspace of size $q<p$ using the factor analysis as a well-known dimension reduction technique. The proposed method is shown to work theoretically well, at a given level of accuracy, if $q$ is known. We assume that $q$ is not known and then approximate the RP for a $p$-dimensional GSM model when $q$ is estimated based on four different scenarios assumed for the pattern of eigenvalues of scale (covariance) matrix. Performance of the proposed approach is demonstrated, from low- to high-dimensional cases, by evaluating RP for the Gaussian distribution through comparison- and simulation-based study.\\
\end{abstract}
\section{Introduction}\label{intro}
Assume that random vector ${\boldsymbol{Y}}^{\top}=(Y_1,Y_2,\cdots,Y_p)$ follows a $p$-dimensional Gaussian (normal) distribution, denoted by ${\cal{N}}_{p}(\boldsymbol{\mu},\Sigma)$, in which $\boldsymbol{\mu}^{\top}=(\mu_{1},\mu_{2}\cdots,\mu_{p})$ is the mean and $\Sigma$ (R) is the covariance (correlation) matrix. The rectangular probability (RP) associated with the hypercube ${\cal{R}}^{p}=\bigl\{ \boldsymbol{y}\in \mathbb{R}^{p} \big \vert \boldsymbol{a} \leq \boldsymbol{y} \leq \boldsymbol{b}; \boldsymbol{a}<\boldsymbol{b}\bigr\}$ is then defined as 
\begin{align}\label{pr0}
{\text{RP}}&=
P({\boldsymbol{a}}< {\boldsymbol{Y}} < {\boldsymbol{b}})\nonumber\\
&=
\int_{{\cal{R}}^{p}} 
\frac{\vert \Sigma\vert^{-\frac{1}{2}}}{(2\pi)^{\frac{p}{2}}}
\exp\Bigl\{-\frac{(\boldsymbol{y}-\boldsymbol{\mu})^{\top}\Sigma^{-1}(\boldsymbol{y}-\boldsymbol{\mu})}{2}\Bigr\} d\boldsymbol{y}\nonumber\\
&=\int_{{\cal{R}}^{p}} {\phi}_{p}(\boldsymbol{y}\vert \boldsymbol{\mu},\Sigma)d\boldsymbol{y},
\end{align}
where
$d\boldsymbol{y}=dy_{1}\times dy_{2}\times\cdots\times dy_{p}$,
${\boldsymbol{a}}^{\top}=(a_1,a_2,\cdots,a_p)$, and ${\boldsymbol{b}}^{\top}=(b_1,b_2,\cdots,b_p)$. Furthermore, let $\Phi_{p}({\boldsymbol{b}}\vert \boldsymbol{\mu},\Sigma)=P({\boldsymbol{Y}}< {\boldsymbol{b}})$ and 
${\text{OP}}=P({\boldsymbol{Y}}> {\boldsymbol{0}})$ denote, accordingly, the cumulative distribution function (CDF) and non-centered orthant probability (OP) associated with random vector ${\boldsymbol{Y}}$ defined as above. We have a centered OP if ${\boldsymbol{\mu}}={\boldsymbol{0}}$.
As an application, computing such quantities as CDF and OP has been a concern with model-based clustering, among them, we refer reader to \cite{cabral2012} (for the Gaussian case), \cite{lee2016finite} (for the Student's $t$ case), and \cite{murray2017hidden} (for the generalized hyperbolic case). There is a long history of computing such quantities as CDF, OP, and RP related to the Gaussian distribution for which an extensive review can be found in \cite{kotz2004continuous}, \cite{miwa2003evaluation}, \cite{10.1007/978-3-319-33507-0_13}, \cite{botev2017normal}, \cite{gassmann2003multivariate}, \cite{azzimonti2018estimating}, and \cite{koyama2015calculation}. In general, known methods for computing these quantities have their own advantages and drawbacks. In what follows, we deal with deficiency and privilege of some methods briefly. \cite{moran1985calculation} proceeded to compute the RP of ${\cal{N}}_{p}(\boldsymbol{0},R)$ by considering a sequence of $p+1$ independent standard univariate Gaussian random variables such as $Z_0,Z_1,\cdots,Z_p$ and further a positive constant such as $A$. If one defines $Y_i=A Z_{i-1}+Z_i$ (for $i=1,2,\cdots,p$), then $\boldsymbol{Y}\sim{\cal{N}}_{p}(\boldsymbol{0},R)$ where $R=\{\rho_{ij}\}=\rho=A/\sqrt{1+A^2}$. He derived a recursive formula that can simply evaluate OP when $\vert \rho \vert \leq 0.5$. A more general case was considered by \cite{dunnett1989algorithm} so that $Y_i=\sqrt{1-\rho^{2}_{i}}Z_{i}+\rho_{i}Z_{0}$ (for $i=1,2,\cdots,p$) in which, as before, $Z_0,Z_1,\cdots,Z_p$ independently follow a standard univariate Gaussian distribution. It is can be seen that, in this case, $\boldsymbol{Y}\sim{\cal{N}}_{p}(\boldsymbol{0},R)$ with $R=\{\rho_{ij}\}=\rho_{i}\rho_{j}$. In this case RP is given by
\begin{align}\label{dunnet}
\textup{RP}=&\frac{1}{\sqrt{\pi}}\int_{0}^{\infty} 
 \prod_{i=1}^{p}
 \biggl[\Phi\Bigl(\frac{b_{i}-\sqrt{2\rho_{i}z}}{\sqrt{1-\rho^{2}_{i}}}\Bigr)-\Phi\Bigl(\frac{a_{i}-\sqrt{2\rho_{i}z}}{\sqrt{1-\rho^{2}_{i}}}\Bigr)\biggr] \exp\{-z^{2}\}d{z}\nonumber\\
&+\frac{1}{\sqrt{\pi}} \int_{0}^{\infty} \prod_{i=1}^{p}\biggl[\Phi\Bigl(\frac{b_{i}+\sqrt{2\rho_{i}z}}{\sqrt{1-\rho^{2}_{i}}}\Bigr)-\Phi\Bigl(\frac{a_{i}+\sqrt{2\rho_{i}z}}{\sqrt{1-\rho^{2}_{i}}}\Bigr)\biggr] \exp\{-z^{2}\}d{z},
\end{align} 
where $\Phi(\cdot)$ is the CDF of the standard univariate Gaussian distribution. \cite{dunnett1989algorithm} then developed a program called \verb+MVNPRD+ to compute RP in (\ref{dunnet}) using the Simpson's rule \cite{kotz2004continuous}. Although methods of \cite{moran1985calculation} (for OP) and \cite{dunnett1989algorithm} (for RP) work effectively,  but are applied only to cases in which $R$ has a special structure. The case in which  $\rho_{ij}=0$ (for $\vert i-j\vert >1$ and $i \neq j=1,2,\cdots,p$) is referred to as the {\it{orthoscheme}} and probabilities thereof are called {\it{orthoscheme probabilities}}. It is shown by \cite{miwa2003evaluation} that each non-centered OP is expressible as the differences between at most $(p-1)!$ non-centered orthoscheme probabilities which are  computed through recursive integration. Based on this property, using a $k$-point numerical evaluation of the non-centered orthoscheme probability,  \cite{miwa2003evaluation} proposed a method that  evaluates non-centered OP accurately. But, the main drawback in using this method is its complexity that demands evaluating about $k\times(p-1)!$ orthoscheme probabilities and hence, application of this method is limited to cases that $p$ is not large. For example, in terms of computational time and for a given standard error (SE) equal to $10^{-4}$, this methods outperforms the MC-based method of \cite{genz1992numerical} only for $p<8$. As another example, we refer to method of \cite{gassmann2003multivariate} that develops the well-known recursive reduction formula due to \cite{plackett1954reduction} for $p\leq 15$. Executing  this accurate approach for $p>15$ takes a long time. Finally, we mention two approaches due to \cite{10.1007/978-3-319-33507-0_13} and \cite{botev2017normal}. While not as accurate as the methods of \cite{miwa2003evaluation} and \cite{gassmann2003multivariate}, the accuracy of approaches introduced by \cite{10.1007/978-3-319-33507-0_13} (for  $p\leq1000$) and \cite{botev2017normal} (for $p\in \mathbb{N}$) is acceptable.
\par In this work, we approximate RP using the factor analysis (FA), well-known technique of dimension reduction. The genesis of FA dates back to the early 20th century when scientists attempt to modelling the concept of {\it{intelligence}} statistically \citep{spearman1961proof,mathai2021factor}. However, the broad utility of this technique is reflected in dimension (variable) reduction that explains the variability of data in high-dimensional case in terms of a smaller number of latent variables referred to as the {\it{common factors}}. For example, in the context of model-based clustering, as well as the eigen-decomposed covariance approach, the FA can facilitate the model-based clustering in high-dimensional by constructing parsimonious covariance structure, see e.g. \cite{tipping1999mixtures}, \cite{mcnicholas2008parsimonious}, \cite{mclachlan2007extension}, \cite{lin2016extending}, and \cite{mclaughlin2024unsupervised}. For useful accounts of other applications of FA, the reader is referred to \cite{fukasaku2025algebraic} and references therein. We will show that RP can be simply approximated within a smaller subspace of size $q<p$. The structure of this work is as follows. In what follows, we give some preliminaries. Section \ref{estim} gives  details for presenting the proposed method. Section \ref{comparison} illustrates the results of some numerical comparisons between the proposed approach and methods proposed by \cite{10.1007/978-3-319-33507-0_13} and \cite{botev2017normal}. Some discussion and further comments are given in \ref{discussion}. The paper concludes with Section \ref{conclusion}.
%
\begin{definition}\label{GSM} ({\bf{Gaussian scale mixture  GSM}}) Suppose random vector $\boldsymbol{X}$ follows a $p$-dimensional zero-location Gaussian distribution with covariance matrix $\Sigma$. For a given positive mixing random variable $G$ with probability density function (PDF) $f(\cdot\vert\boldsymbol{\theta})$ in which $\boldsymbol{\theta}$ is the family parameter, the $p$-dimensional random vector $\boldsymbol{Y}$ 
is said to follow a Gaussian scale mixture model if
\begin{align}\label{multi-GSM-1}
\boldsymbol{Y}\mathop=\limits^d\boldsymbol{\mu} + \frac{\boldsymbol{X}}{\sqrt{\eta(G)}},
\end{align}
where ``$\mathop=\limits^d$'' denotes the identity in distribution and $\boldsymbol{\Psi}=(\boldsymbol{\mu},\Sigma, \boldsymbol{\theta})$ in which $\boldsymbol{\mu}$ is the location vector and $p \times p$ positive definite matrix $\Sigma$ is the scale matrix. Obviously identity (\ref{multi-GSM-1}) admits the following hierarchy
\begin{align}\label{multi-GSM-2}
\boldsymbol{Y}\big \vert G=g &\sim {\cal{N}}_{p}\Bigl(\boldsymbol{\mu},\frac{\Sigma}{\eta(g)}\Bigr),\nonumber\\
G &\sim f(g\vert\boldsymbol{\theta}).
\end{align}
\end{definition} 
The FA is a statistical approach that allows to represent a given $p$-dimensional vector $\boldsymbol{X}$ in terms of a vector of $q$ $(q<p)$ latent variables (common factors) denoted by $\boldsymbol{U}^{\top}=(U_1,\cdots,U_q)$. That is,
 \begin{align}\label{multi-GSM-3}
 \boldsymbol{X} \mathop=\limits^d \boldsymbol{\mu}+{L} \boldsymbol{U}+ \boldsymbol{Z},
 \end{align} 
where $\boldsymbol{U}$ and $\boldsymbol{Z}\sim {\cal{N}}_{p}(\boldsymbol{0},D)$ are independent. The random vector $\boldsymbol{Z}$ is called sometimes vector of {\it{specific factors}}, $D={\text{diag}}\{d_1,\cdots,d_{q}\}$, and matrix $L$ (of size ${p\times q}$) is referred to as the matrix of {\it{loading factors}}. If $\boldsymbol{U}\sim {\cal{N}}_{q}(\boldsymbol{0},\boldsymbol{I}_{q})$ where $\boldsymbol{I}_{q}$ stands for an identity matrix of size $q\times q$, then $\boldsymbol{X}\sim {\cal{N}}_{p}(\boldsymbol{\mu},\Sigma)$ in which
 \begin{align}\label{multi-GSM-4}
 \Sigma = L L^{\top} + D.
 \end{align}
The art of the FA is to reduce significantly the number of unknown parameters of the model. In fact, there are $p(q+1) - q(q-1)/2$ free parameters to be estimated in right-hand side of (\ref{multi-GSM-4}) that is significantly less than $p(p+1)/2$, the number of parameters within $\Sigma$ in left-hand side of (\ref{multi-GSM-4}).
\section{Proposed method}\label{estim}
In this section, we are willing to approximate the RP for the GSM model represented in (\ref{multi-GSM-1}). Suppose that quantities $\hat{L}=\{\hat{l}_{ij}\}$ and $\hat{D}={\text{diag}}(\hat{d}_{1},\cdots,\hat{d}_{p})$ are, respectively, estimator of $L$ and $D$ in (\ref{multi-GSM-3}). While we proceed to estimate these quantities, for rationale, it is necessary to answer this question that ``is representation  (\ref{multi-GSM-4}) unique ?'' The answer is negative, since the right-hand side of (\ref{multi-GSM-4}) is not well-defined (identifiable). In fact,  for any two different choices of the loading matrix such as $L$ and $L^{\star}=L\times A$, in which $A$ is a given orthogonal $q \times q$ matrix, we have
\begin{align}\label{ident}
\Sigma={L} L^{\top} +D={L^{\star}}{ L^{\star}}^{\top} +D,
\end{align}
or
\begin{align}\label{ident}
 \boldsymbol{X} \mathop=\limits^d \boldsymbol{\mu}+{L} \boldsymbol{U}+ \boldsymbol{Z}\mathop=\limits^d \boldsymbol{\mu}+{L^{\star}} \boldsymbol{U}+ \boldsymbol{Z}.
\end{align}
This means that unfortunately estimated loading matrix within FA will not be unique and this fact will confuse the user because of  different compilation. To circumvent this issue, the well-known maximum likelihood (ML) estimator of $L$ and $D$ are evaluated subject to this constrain that
\begin{align}\label{constraint}
LD^{-1}L^{\top}, 
\end{align}
is a diagonal matrix \citep{johnson2002applied,mathai2021factor}. Fortunately, for our purposes, uniqueness of $L$ is not necessary since interpreting of the estimated loading matrix is not the goal of this study. 
Below, Proposition \ref{prop1} gives the ML estimators of $L$ and $D$, respectively shown by $\hat{L}$ and $\hat{D}$, without applying the constraint (\ref{constraint}).
\begin{proposition}\label{prop1}
In what follows, random vector $\boldsymbol{Y}$ comes from the GSM model as Definition \ref{GSM} and $q$ is the number of common factors that is assumed to be known or estimated as $\hat{q}$. The ML estimators of $L$ and $D$ are given by 
\begin{align}
\hat{L}=&E[\eta(G)]\times L^{(0)}\bigl(\boldsymbol{I}_{q}+\bigl[E[\eta(G)]-1\bigr]\times {L^{(0)}}^{\top}\Sigma^{-1} {L}^{(0)}\bigr)^{-1},\label{L000-hat}\\
\hat{D}=&E[\eta(G)]\times{\text{diag}}(\Sigma-LL^{\top}),\label{d000-hat}
\end{align}
where $E[\eta(G)]$ is the expected value of $\eta(G)$ and $L^{(0)}= \sum_{k=1}^{{q}}\sqrt{e_{(k)}}\boldsymbol{v}_{(k)}$ in which $e_{(k)}$ denotes the $k$-th largest eigenvalue of $\Sigma$ and $\boldsymbol{v}_{(k)}$ is the eigenvector associated with $e_{(k)}$. 
\end{proposition}
{\bf{Proof:}} See Appendix \ref{app2}.\\
Evidently, for the Gaussian and Student's $t$ cases, expression (\ref{L000-hat}) turns into $L= L^{(0)}$.
Below, Proposition \ref{prop2} gives an approximation $\widehat{{\text{RP}}}$, of ${\textup{RP}}$ where random vector $\boldsymbol{Y}$ follows the GSM model  (\ref{GSM}).
\begin{proposition}\label{prop2}
Let $\hat{L}=\{\hat{l}_{ij}\}$ and $\hat{D}={\text{diag}}(\hat{d}_{1},\hat{d}_{2},\cdots,\hat{d}_{p})$ to be estimators of $L$ and $D$ provided by Proposition \ref{prop1}. An approximation of RP associated with the GSM model (\ref{multi-GSM-1}) is
\begin{align}\label{prob2}
\widehat{{\textup{RP}}}=&\int_{0}^{1}\int_{{[0,1]}^{\hat{q}}} 
 \prod_{i=1}^{p}
 \biggl[\Phi\Bigl(\frac{\sqrt{\eta(F^{-1}_{G}(v))}(b_{i}-\mu_{i})  -\sum_{j=1}^{\hat{q}}\hat{l}_{ij}\Phi^{-1}(w_{j})}{\sqrt{\hat{d}_{i}}}\Bigr)\nonumber\\
&- \Phi\Bigl(\frac{\sqrt{\eta(F^{-1}_{G}(v))}(a_{i}-\mu_{i})- \sum_{j=1}^{\hat{q}}\hat{l}_{ij}\Phi^{-1}(w_{j})}{\sqrt{\hat{d}_{i}}}\Bigr)\biggr] d\boldsymbol{w}dv,
\end{align}
where $F_{G}(\cdot)$ and $F^{-1}_{G}(\cdot)$ are the CDF and quantile function associated with the mixing random variable $G$, accordingly.
\end{proposition}
{\bf{Proof:}} Substitute $\hat{L}$ from (\ref{L000-hat}) in place $L$ after eliminating the location vector $\boldsymbol{\mu}$ from (\ref{multi-GSM-3}) and then replace the resultant in place of $\boldsymbol{X}$ in right hand side of (\ref{multi-GSM-1}), we notice that 
\begin{align}\label{multi-GSM-5}
\boldsymbol{Y}\mathop=\limits^d \boldsymbol{\mu} + \frac{\hat{L} \boldsymbol{U} + \boldsymbol{Z}}{\sqrt{\eta(G)}}.
\end{align}
We can write 
\begin{align*}
\widehat{{\text{RP}}}=&\int_{\mathbb{R}^{+}}\int_{\mathbb{R}^{\hat{q}}}f_{G}(g\vert \boldsymbol{\theta}) {\phi}_{q}(\boldsymbol{u}\vert \boldsymbol{0},\boldsymbol{I}_{\hat{q}}) \nonumber\\
&\times P\bigl[\sqrt{\eta(g)}(\boldsymbol{a}-\boldsymbol{\mu})-\hat{L} \boldsymbol{u}\leq \boldsymbol{Z}\leq \sqrt{\eta(g)}(\boldsymbol{b}-\boldsymbol{\mu})-\hat{L} \boldsymbol{u}\bigr]d\boldsymbol{u}dg.
\end{align*}
Since marginals of $ \boldsymbol{Z}$ are assumed to be independent, it follows that
\begin{align}\label{prob1}
\widehat{{\text{RP}}}=&\int_{\mathbb{R}^{+}}\int_{{\mathbb{R}}^{\hat{q}}}f_{G}(g\vert \boldsymbol{\theta}) {\phi}_{\hat{q}}(\boldsymbol{u}\vert \boldsymbol{0},\boldsymbol{I}_{\hat{q}}) \nonumber\\
&\times
 \prod_{i=1}^{p} \Bigl[\Phi\Bigl(\frac{\sqrt{\eta(g)}(b_{i}-\mu_{i})- \sum_{j=1}^{\hat{q}}\hat{l}_{ij}u_{j}}{\sqrt{\hat{d}_{i}}}\Bigr)-
 \Phi\Bigl(\frac{\sqrt{\eta(g)}(a_{i}-\mu_{i})- \sum_{j=1}^{\hat{q}}\hat{l}_{ij}u_{j}}{\sqrt{\hat{d}_{i}}}\Bigr)\Bigr] d\boldsymbol{u}dg.
\end{align}
On coming to the numerical evaluation of (\ref{prob1}), we consider two changes of the variable by writing $F_{G}(g)=v$ and $\Phi(u_{j})=w_{j}$, for $j=1,\cdots,\hat{q}$. It follows that
\begin{align}\label{prob2}
\widehat{{\text{RP}}}=&\int_{0}^{1}\int_{{[0,1]}^{\hat{q}}} 
 \prod_{i=1}^{p}
 \biggl[\Phi\Bigl(\frac{\sqrt{\eta(F^{-1}_{G}(v))}(b_{i}-\mu_{i})  -\sum_{j=1}^{\hat{q}}\hat{l}_{ij}\Phi^{-1}(w_{j})}{\sqrt{\hat{d}_{i}}}\Bigr)\nonumber\\
&- \Phi\Bigl(\frac{\sqrt{\eta(F^{-1}_{G}(v))}(a_{i}-\mu_{i})- \sum_{j=1}^{\hat{q}}\hat{l}_{ij}\Phi^{-1}(w_{j})}{\sqrt{\hat{d}_{i}}}\Bigr)\biggr] d\boldsymbol{w}dv,
\end{align}
The proof is complete.
\par Relation (\ref{prob2}) specializes to $\widehat{{\text{RP}}}$ of the Gaussian distribution if we let $G$ to be degenerated at one. In such case, since $F^{-1}_{G}(v)=1$ for $v \in [0,1]$, then
\begin{align}\label{prob3}
\widehat{{\text{RP}}}=&\int_{{[0,1]}^{\hat{q}}} 
 \prod_{i=1}^{p}
 \biggl[\Phi\Bigl(\frac{b_{i}-\mu_{i}  -\sum_{j=1}^{\hat{q}}\hat{l}_{ij}\Phi^{-1}(w_{j})}{\sqrt{\hat{d}_{i}}}\Bigr)\nonumber\\
&- \Phi\Bigl(\frac{a_{i}-\mu_{i}- \sum_{j=1}^{\hat{q}}\hat{l}_{ij}\Phi^{-1}(w_{j})}{\sqrt{\hat{d}_{i}}}\Bigr)\biggr] d\boldsymbol{w}.
\end{align} 
In what follows, Algorithm \ref{RP} describes how to evaluate $\widehat{{\text{RP}}}$  associated with any given GSM model for which $F^{-1}_{G}(\cdot)$ has close form or generating from $G$ is possible straightforwardly. The SE of $\widehat{{\text{RP}}}$, proposed in this work, is by default 0.005, but can be adapted for other levels. Less work is required if less accuracy is enough, but one major difficulty of the Monte Carlo method is that implementing time becomes about 100 times in order to decrease one decimal place the magnitude of the estimation error. If the demanded SE, denoted by ${\text{SE}}_{d}$, is less than 0.005, then we may modify $\widehat{{\text{RP}}}$ by multiplying ${\text{SE}}_{d}$ by $N \in \mathbb{N}$ such that ${\text{SE}}_{d}\times \sqrt{N}$ is close enough to 0.005, and then run Algorithm \ref{RP} for $N$ times. The final estimator $\widehat{{\text{RP}}}$ with ${\text{SE}}_{d}\approx 0.005/\sqrt{N}$ is the average of $N$ numbers of $\widehat{{\text{RP}}}$'s each obtained with SE of level 0.005. 
\begin{algorithm}
\caption{ Evaluating $\widehat{{\text{RP}}}$ for the GSM model with ${\text{SE}}=0.005$}
\label{RP}
\begin{algorithmic}[1]
\State Read $\boldsymbol{a}$, $\boldsymbol{b}$, $\boldsymbol{\mu}$, $\Sigma$, $\boldsymbol{\theta}$, given ${\text{SE}}=0.005$, and quantile function of mixing distribution $F^{-1}(\cdot\vert\boldsymbol{\theta} )$;
\State Evaluate $\hat{q}$ using Algorithm \ref{optimalq} and further $\hat{L}=\{\hat{l}_{ij}\}$ and $\hat{D}={\text{diag}}(\hat{d}_{1},\hat{d}_{2},\cdots,\hat{d}_{p})$ using Proposition \ref{prop1};
\State Set $\boldsymbol{s}^{\top}=(0,0,\cdots)$ to be a vector of zeros; 
\State Set $j = 0$, $\epsilon=5\times 10^{-3}$, and $\delta=1$;
\While{ $\delta > \epsilon$ }
 \State Set $i = 1$ and ${\text{Prod}}=1$;
\While{ $i \leq p$}
\State Generate realizations $w_{1},\cdots,w_{\hat{q}+1}$ from ${\cal{U}}(0,1)$; 
\State Set $m_i = \sum_{k=1}^{q} \hat{l}_{ik}\times \Phi^{-1}(w_{k}) $;
 \State ${\text{Prod}}= \Bigl[\Phi\Bigl( \frac{ (b_{i} -\mu_{i})\times F^{-1}(w_{\hat{q}+1}\vert\boldsymbol{\theta})- m_{i} }{\sqrt{\hat{d}_{i}}} \Bigr)-\Phi\Bigl( \frac{ (a_{i} -\mu_{i})\times F^{-1}(w_{\hat{q}+1}\vert\boldsymbol{\theta})- m_{i} }{\sqrt{\hat{d}_{i}}} \Bigr)\Bigr]\times {\text{Prod}}$ ;
 \State Set $i = i +1$;
     \EndWhile  
     \State {\bf{end}}
     \State $j = j + 1$;
\State $s_{j}= {\text{Prod}}$;
\State $\delta =  \frac{1}{\sqrt{j}}\sqrt{{\text{Var}}\bigl[\boldsymbol{s}_{1:j}\bigr]}$ where $\boldsymbol{s}_{1:j}$ consists of the first $j$ elements of vector $\boldsymbol{s}$;
     \EndWhile  
     \State {\bf{end}}
     \State Return $\widehat{{\text{RP}}}=\sum_{r=1}^{j}s_{r}/j$ with ${\text{SE}}=0.005$.
\end{algorithmic}
\end{algorithm}
\subsection{Number of common factors}
\begin{figure*}
\centering{}
\includegraphics[width=70mm, height=60mm]{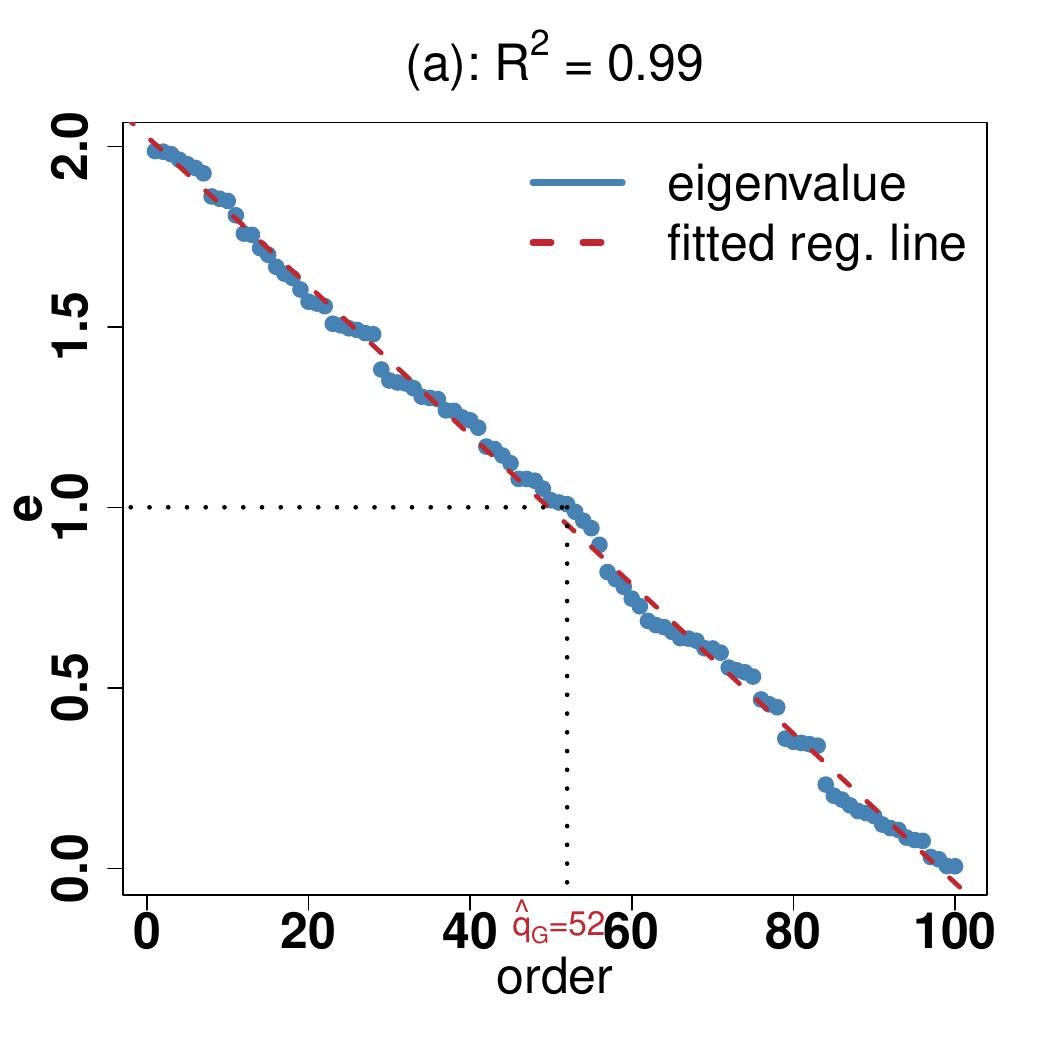}
\includegraphics[width=70mm, height=60mm]{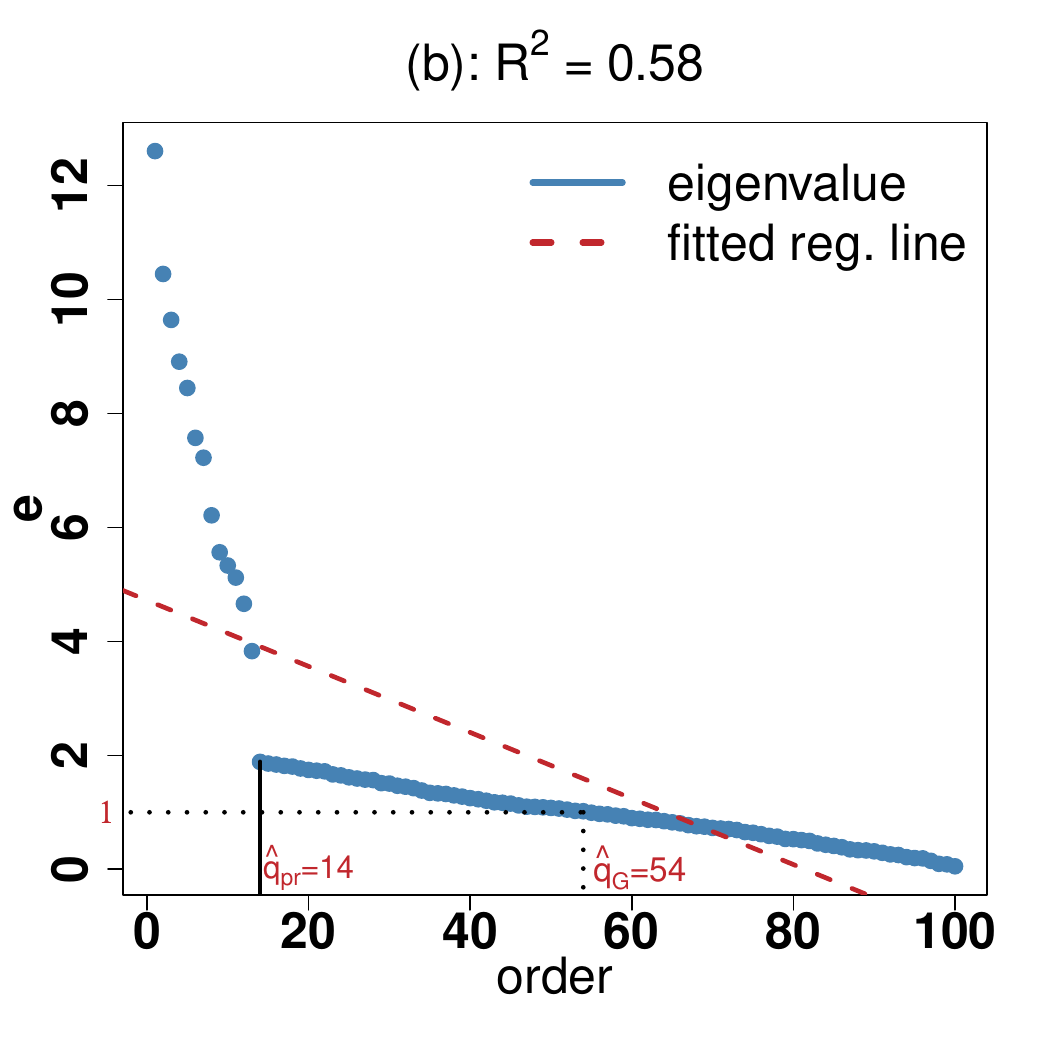}
\includegraphics[width=70mm, height=60mm]{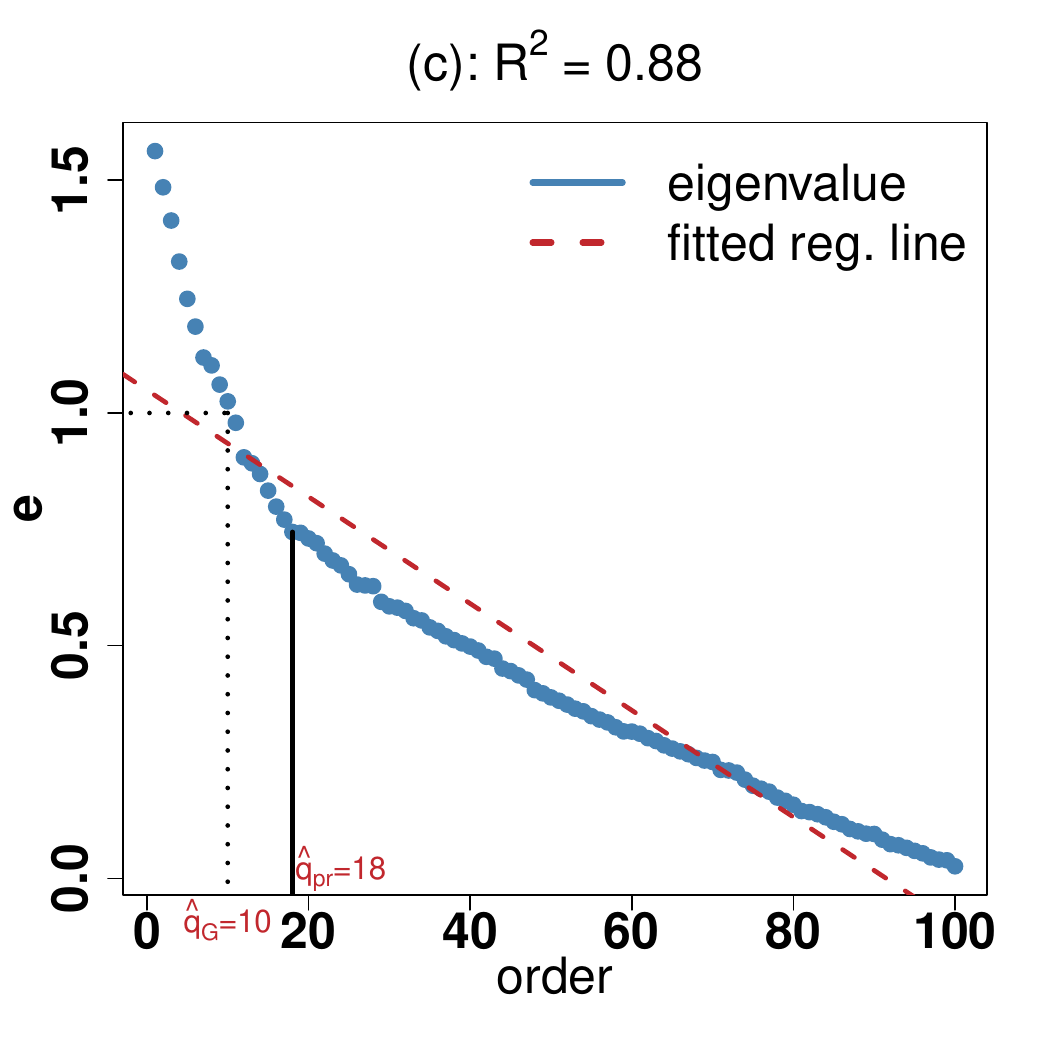}
\includegraphics[width=70mm, height=60mm]{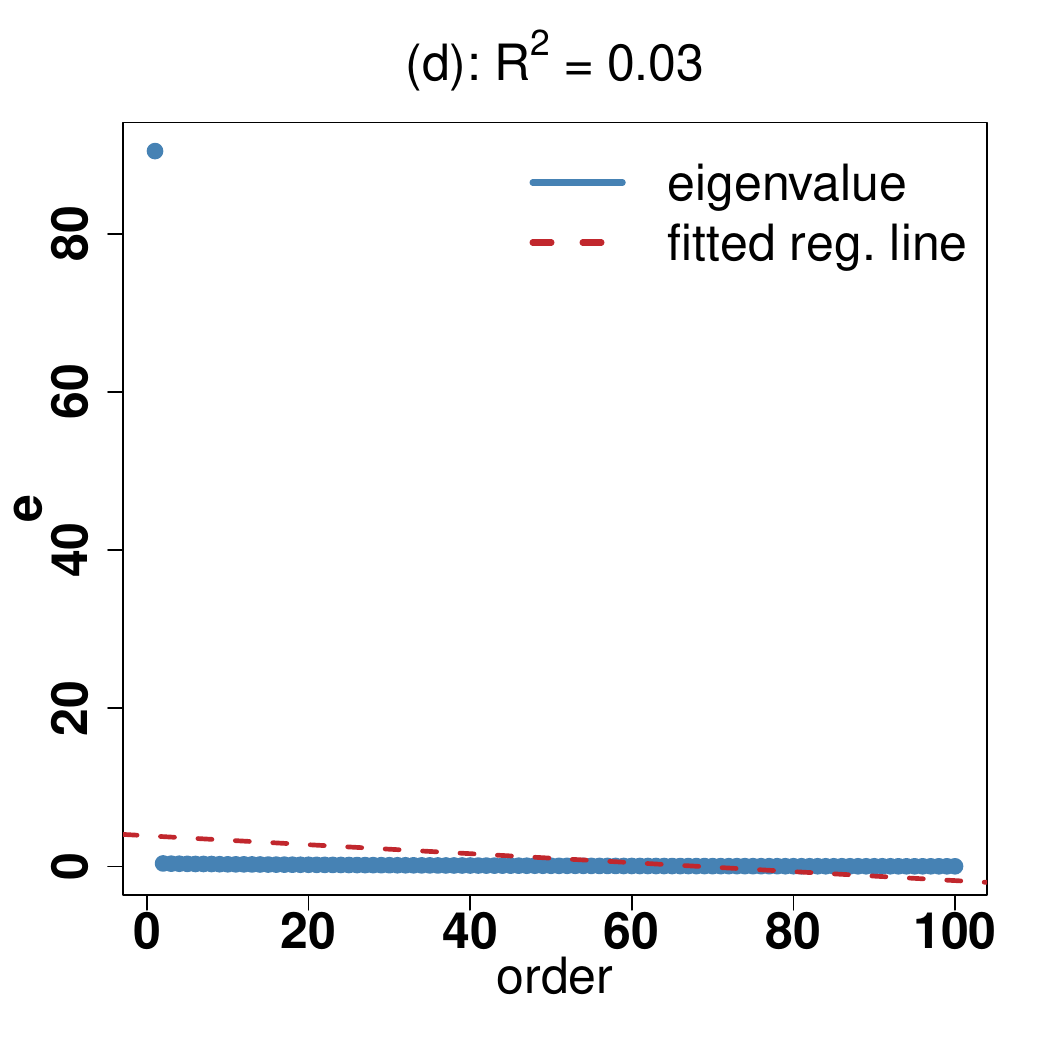}
\caption{Four patterns, including (a): nearly linear, (b): broken, (c): reverse $J$-shaped, and (d): reverse $J$-shaped with outlier, for the structure of simulated eigenvalues when $q=20$ and $p=100$.}
\label{fig1}
\end{figure*}

Main drawback of the presented method in this work is its dependency on unknown quantity $q$. There exist several methods in order to determine $q$, among them,   the reader may refer to \cite{peres2005many} and \cite{garrido2011performance}. Each method has its own merits and drawbacks. Some of the proposed approaches, e.g. the minimum average partial method  \cite{velicer1976determining}, can be expensive when dealing with a high-dimensional factor analysis. As a simple method, Guttman \citep{guttman1954some} suggests the estimator of ${q}$, denoted by $\hat{q}_{G}$, to be the number of eigenvalues of $\Sigma$ which are greater than one. However, albeit its simplicity, this method is not reliable.
One idea for finding $\hat{q}$ is to keep the standard error of integrand in (\ref{prob3}) as small as possible. 
However, evaluating $\hat{q}$ using this approach requires fining the minimum of the standard error of integrand in (\ref{prob3}) for $q=1,\cdots,p-1$ that is computationally intensive when both of $p$ and $q$ are large. We rather would prefer to find $\hat{q}$ based on the pattern of ordered (from largest to the smallest) eigenvalues of $\Sigma$ (or $R$). For our purposes, Figure \ref{fig1} illustrates four scenarios for evaluating $\hat{q}_{pr}$ (proposed estimator of $\hat{q}$ in this work) in which the true value of common factors is $q=20$ and $p=100$ eigenvalues are associated with the simulated $\Sigma=LL+D$. These four scenarios are described as follows.
\begin{enumerate}
\item {\it{nearly linear}}: in this scenario $\vert\rho_{ij}\vert$'s (for $i\neq j= 1,2,\cdots,p$)  are small and eigenvalues appear as a straight line or decay linearly like to Figure \ref{fig1}(a). 
If $\rho_{ij}\approx 0$ and $q=p$, then it follows from decomposition (\ref{multi-GSM-4}) that $D\approx \boldsymbol{0}$ where $\boldsymbol{0}$ indicate the null matrix. Hence, $L L^{\top}$ incorporates almost all of information of $\Sigma$, that is $L L^{\top} \approx \Sigma$. When $q\neq p$, then both of matrices $D$ and $L L^{\top}$ share jointly the information of $\Sigma$. In the limiting case, when $q=1$, since $\Sigma$ is diagonal (or nearly diagonal), then almost all of information of $\Sigma$ is explained by the diagonal matrix $D$ that means $L L^{\top}\approx\boldsymbol{0}$ or equivalently $L\approx\boldsymbol{0}$. In limiting case we have $\sigma_{ii}\approx d_{i}$ (for $i=1,2,\cdots,p$) and
\begin{align}\label{prob4}
\widehat{{\text{RP}}}\approx\int_{{[0,1]}^{\hat{q}}} 
 \prod_{i=1}^{p}
 \biggl[\Phi\Bigl(\frac{b_{i}-\mu_{i}}{\sqrt{\hat{d}_{i}}}\Bigr)
        - \Phi\Bigl(\frac{a_{i}-\mu_{i}}{\sqrt{\hat{d}_{i}}}\Bigr)\biggr] d\boldsymbol{w}= \prod_{i=1}^{p}
 \biggl[\Phi\Bigl(\frac{b_{i}-\mu_{i}}{\sqrt{\hat{d}_{i}}}\Bigr)
- \Phi\Bigl(\frac{a_{i}-\mu_{i}}{\sqrt{\hat{d}_{i}}}\Bigr)\biggr],
\end{align} 
that is the rectangular probability associated with the independent marginals. The pattern of eigenvalues in the such a case is shown in Figure \ref{fig1}(a). Argument above show that when $\Sigma$ is diagonal or nearly diagonal (with eigenvalues correspond to Figure \ref{fig1}(a)), then $\hat{q}_{pr}=1$ regardless of the fact that if eigenvalues are greater than one or not. Our study reveals that if linear relationship (LR) between eigenvalues holds, then $\hat{q}_{pr}=1$, otherwise $\hat{q}_{pr}>1$. It is worth to note that, we accept the LR property if the coefficient of determination of the fitted regression line to the ordered eigenvalues is greater than 0.95, that is $r^2\geq 0.95$. 
\item {\it{broken}}: in this scenario that $\vert\rho_{ij}\vert$'s are not small, the eigenvalues decay while involving an ``elbow'' (a point where the sequence of eigenvalues flattens into scree) similar to Figure \ref{fig1}(b). If the LR property is rejected, we follow a method similar to that of \citep{cattell1966scree} for finding $\hat{q}_{pr}$. On coming to the evaluation of $\hat{q}_{pr}$ in this scenario, we write $p_m=\lfloor p/2\rfloor$ to denote the smallest integer greater than or equal to $p/2$, $\boldsymbol{x}=\{1,\cdots,p_{m}\}$ to be the set of indices, and $m=(\log e_{(p_{m})}- \log e_{(1)})/(p_{m}-1)$. We suggest $\hat{q}_{pr}$ to be such an index $i \in\boldsymbol{x}$ that yields the greatest distance between $\log \boldsymbol{e}$ and $h_{1}(i)=m\times (i-1)+\log e_{(1)}$. It is worthwhile to note that condition $pq+p<p(p+1)/2$ requires $q<p_{m}$.
\item {\it{reverse $J$-shaped}}:  in this scenario that $\vert\rho_{ij}\vert$'s are not small, the eigenvalues decay with a pattern like to reverse $J$-shaped as seen in Figure \ref{fig1}(c). In such a case, we follow the same method for evaluating $\hat{q}_{pr}$ as suggested in the second scenario.
\item {\it{reverse $J$-shaped with outlier}}: in this scenario $\vert\rho_{ij}\vert$'s are close together meaning that $\Sigma$ is almost equicorrelated. In such a case, the first (largest) eigenvalue plays the role of ``outlier'' since it gets very far from the remaining eigenvalues that are very close together (or decay smoothly with a pattern varies from linear to reverse $J$-shaped) regardless of their size whether or not below one. The first eigenvalue itself can explain a large part of total variation (more than 70\%, say) of $\Sigma$. This scenario is shown in Figure \ref{fig1}(d). Evidently, we should suggest $\hat{q}_{pr}=1$, but our study shows that more accurate evaluation of $\widehat{{\text{RP}}}$ is possible if we let $\hat{q}_{pr}$ to be larger. To evaluate $\hat{q}_{pr}$, first we use diagnostic to detect whether a scenario includes outlier or not. We define a scenario involves outlier if $e_{(1)}/\sum_{i=1}^{p}e_{(i)}\geq 0.5$. If there is an outlier, then we suggest
 \begin{align*}
\hat{q}_{pr}=\arg \min_{2 \leq j \leq q_{max}} \frac{\sum_{i=1}^{j}e_{(i)}}{\sum_{i=1}^{p}e_{(i)}} \geq 0.95,
\end{align*}
where, as it is seen, we restrict $\hat{q}_{pr}$ to be less than $\hat{q}_{max}$ that is the greatest integer value less than root $x$, of the equation $h_{2}(x)=\vert p-x-\sqrt{p+x}\vert$, for $x<p$. If three is not outlier, we follow the second scenario to find $\hat{q}_{pr}$.  
\end{enumerate}
Our proposed rule suggests $\hat{q}_{pr}=14$ for the second scenario (Figure \ref{fig1}(b)) and $\hat{q}_{pr}=18$ for the third scenario (Figure\ref{fig1}(c)). Estimator  $\hat{q}_{pr}$, compared to $\hat{q}_{G}$, works better in two latter cases. In what follows, Algorithm \ref{optimalq} describes how to evaluate $\hat{q}_{pr}$.
\begin{algorithm}
\caption{ Evaluation of $\hat{q}_{pr}$}
\label{optimalq}
\begin{algorithmic}[1]
\State Read $\Sigma$ and compute its eigenvalues denoted, in descending order, as $e_{(1)} \geq e_{(2)}\geq \cdots \geq e_{(p)}$;
\State Compute the coefficient of determination $r^2$, associated with the regression of response variable $\boldsymbol{y}^{\top}=\boldsymbol{e}=(e_{(1)},e_{(2)}, \cdots, e_{(p)})$ on independent variable $\boldsymbol{x}^{\top}=(x_{1},x_{2},\cdots,x_{p})=(1,2,\cdots,p)$;
\If { $r^2 >0.95$ }
\begin{align*}
\hat{q}_{pr}=1;
\end{align*}
\Else
\State Compute $C=e_{(1)}/s_e$ where $s_e=\sum_{i=1}^{p}e_{(i)}$;
\If { $r^2 \leq 0.95$ and $C\geq0.5$}
\begin{align*}
\hat{q}_{pr}=\arg \min_{2 \leq j \leq \lfloor q_{max}\rfloor} \frac{\sum_{i=1}^{j}e_{(i)}}{s_e} \geq 0.95,
\end{align*}
\State where $\lfloor q_{max}\rfloor$ is the root $u$, of the equation $h_{2}(u)=\vert p-u-\sqrt{p+u}\vert$, for $u<p$;
\Else
\begin{align*}
\hat{q}_{pr}=\arg \max_{2 \leq i \leq p_m} \Big \vert  h_{1}(x_{i})- \log e_{(i)} \Big \vert,
\end{align*}
\State where $p_m=\lfloor p/2\rfloor$ is be smallest integer greater than or equal to $p/2$ and $h_{1}(u)=m\times (u-1)+\log e_{(1)}$ in which $m=(\log e_{(p_{m})}- \log e_{(1)})/(p_{m}-1)$;
\EndIf  
 \State {\bf{end}}
\EndIf
 \State {\bf{end}}
\State Return $\hat{q}_{pr}$.
\end{algorithmic}
\end{algorithm}
\begin{figure*}
\centering{}
\includegraphics[width=70mm, height=55mm]{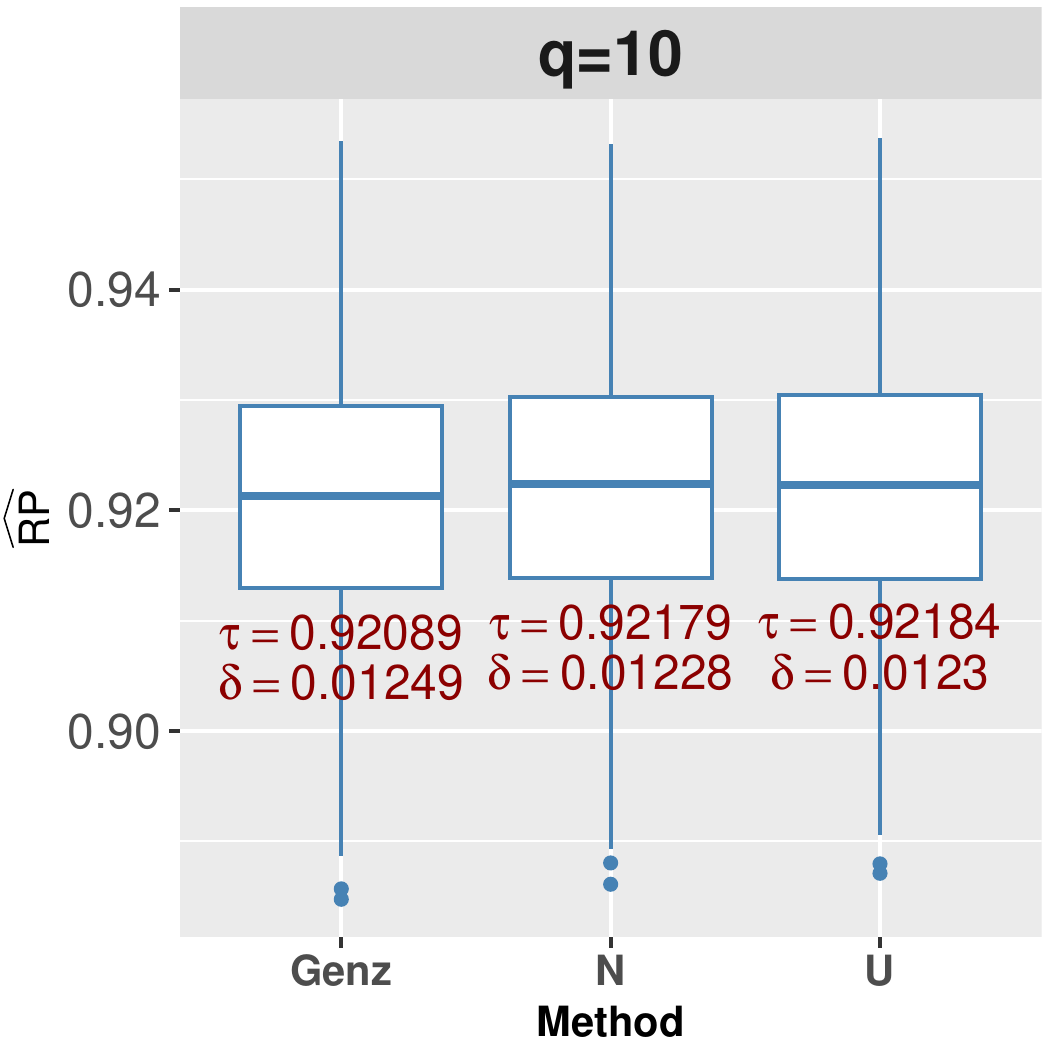}
\includegraphics[width=70mm, height=55mm]{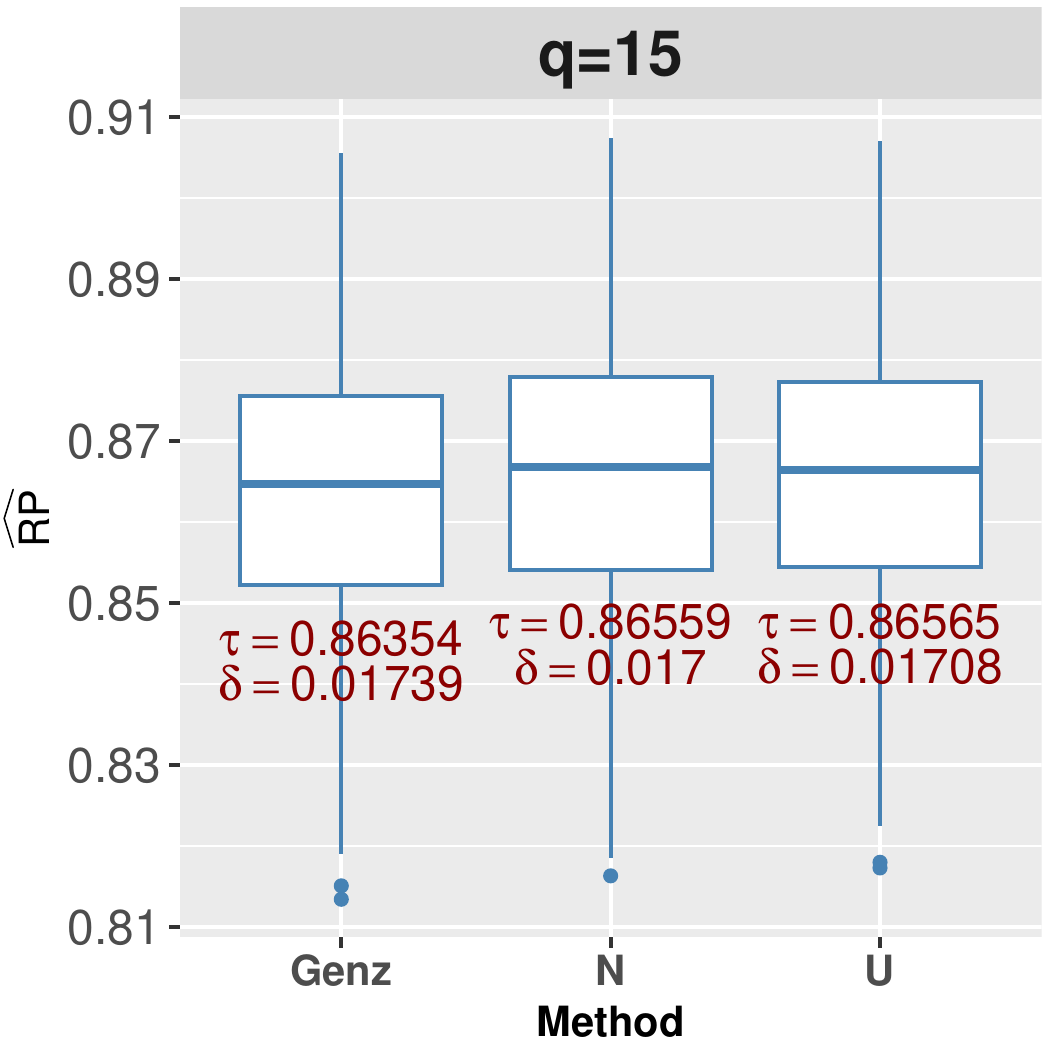}\\
\includegraphics[width=70mm, height=55mm]{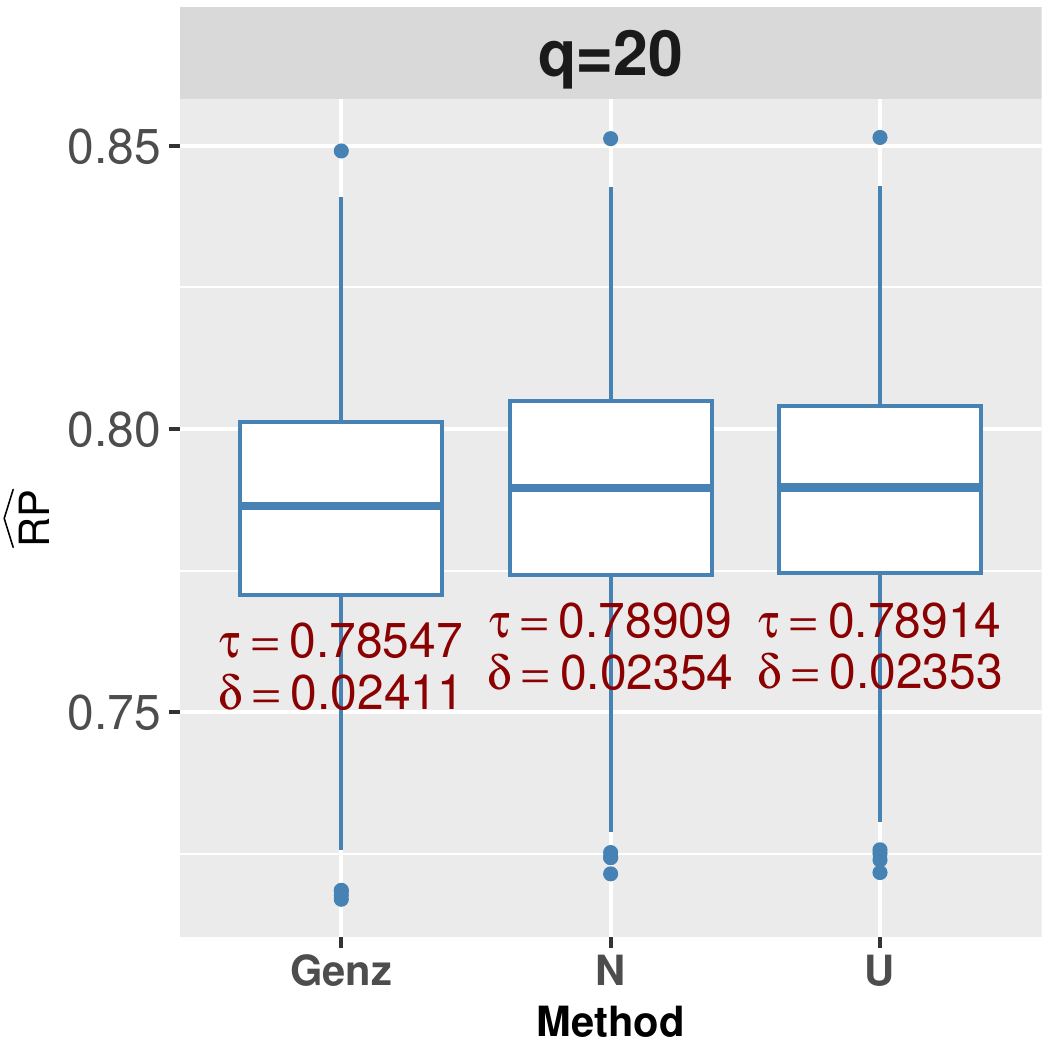}
\includegraphics[width=70mm, height=55mm]{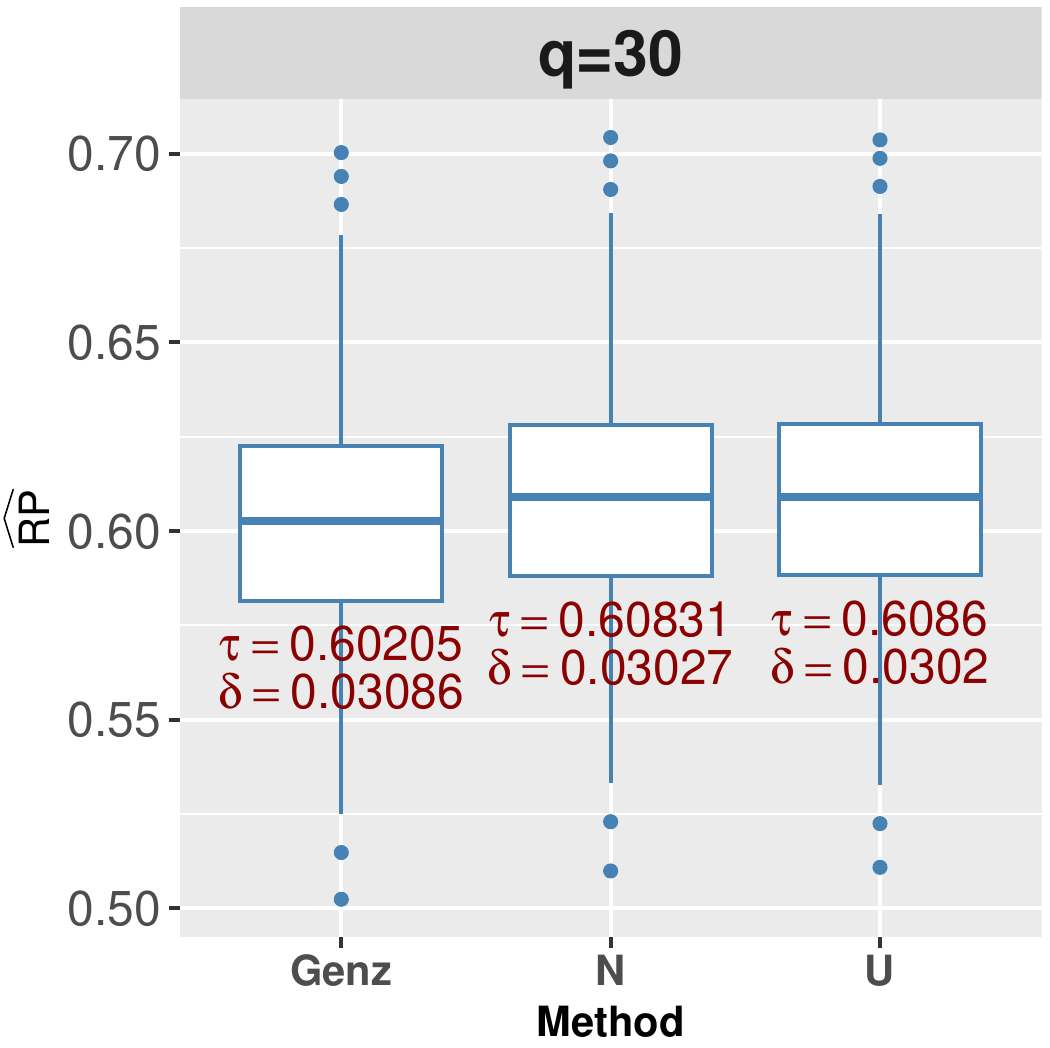}\\
\caption{Boxplot of $\widehat{{\text{RP}}}$ when pattern of eigenvalues, associate with the covariance matrix of ${\cal{N}}_{100}(\boldsymbol{0},\Sigma)$, follows the second (broken) scenario. Quantities $\tau$ and $\delta$ are, respectively, the mean and SE of $\widehat{{\text{RP}}}$ based on $N=500$ runs.}
\label{fig2}
\end{figure*}
\begin{figure*}
\centering{}
\includegraphics[width=70mm, height=55mm]{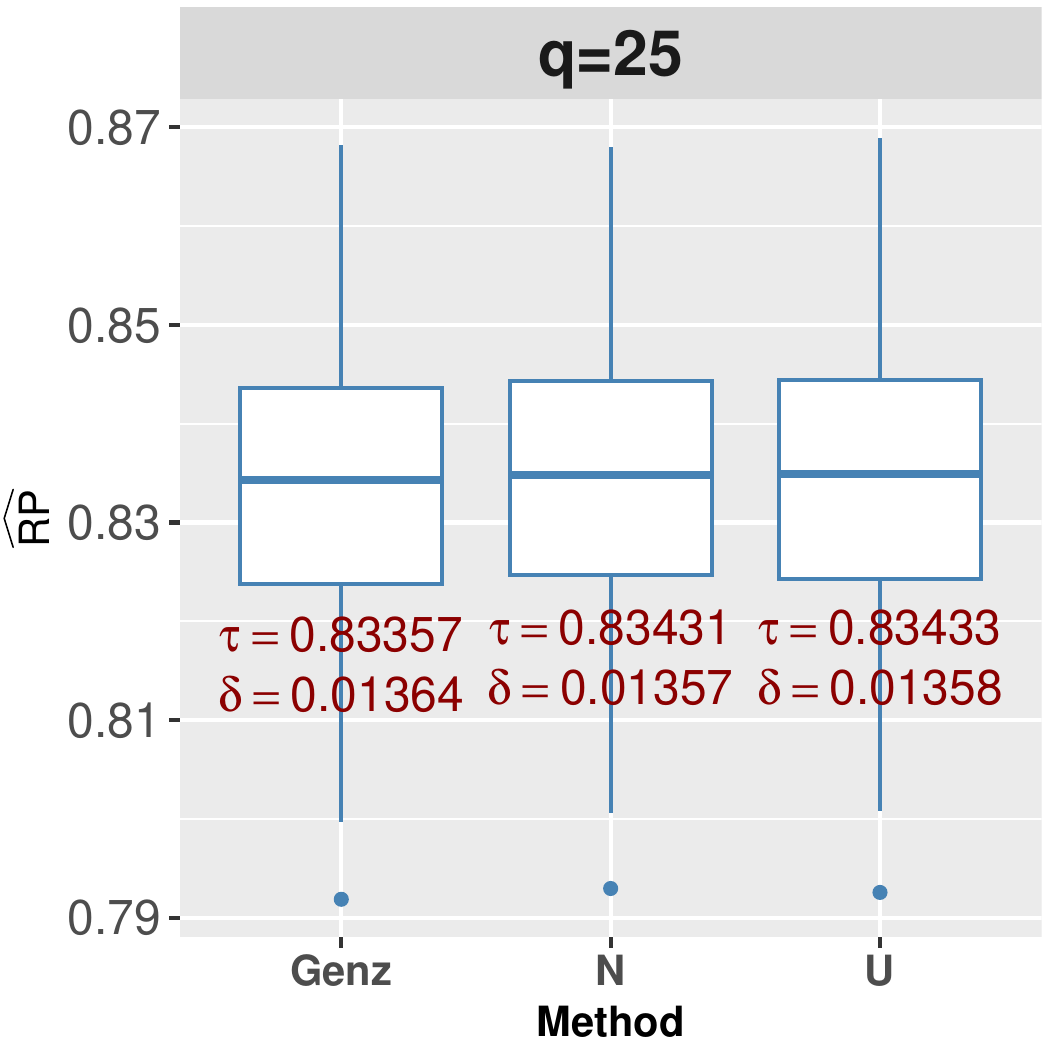}
\includegraphics[width=70mm, height=55mm]{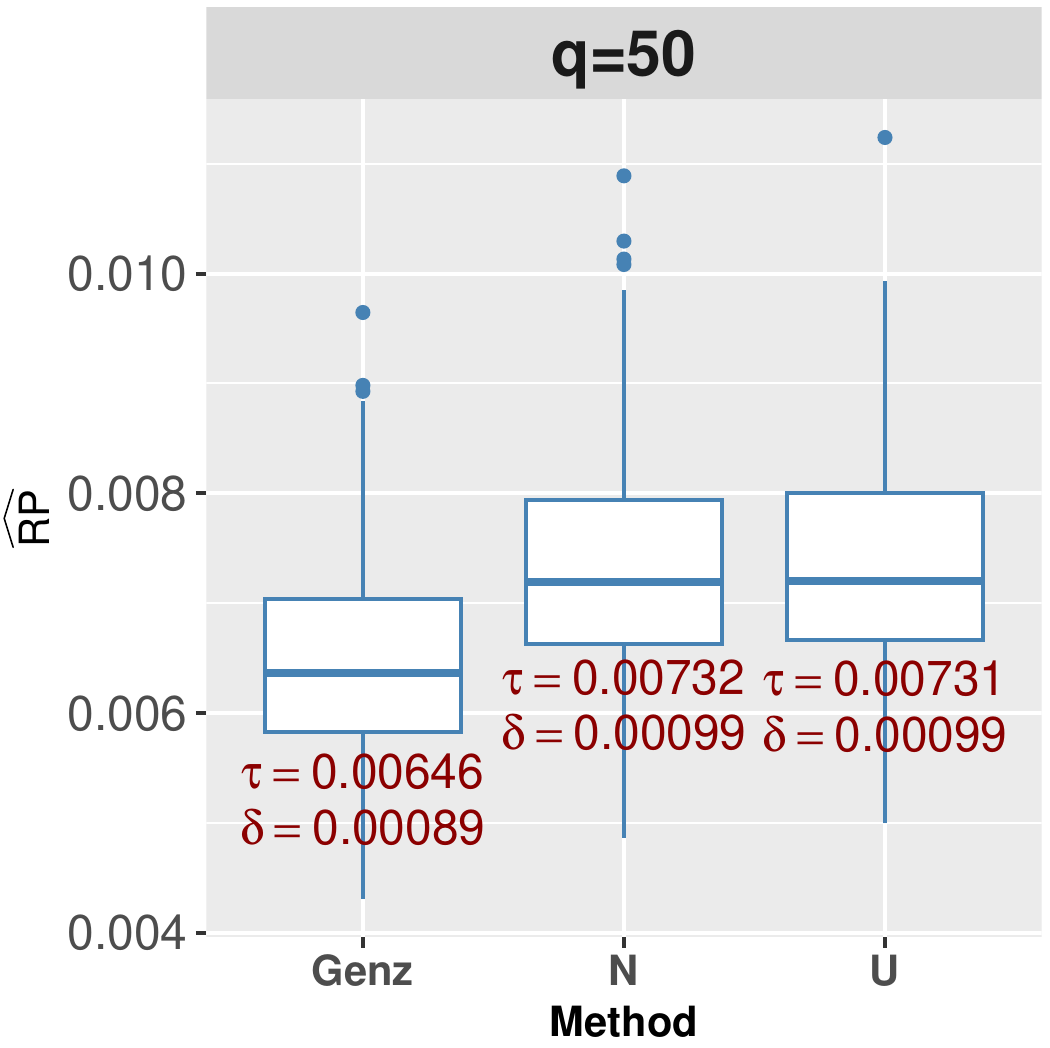}\\
\includegraphics[width=70mm, height=55mm]{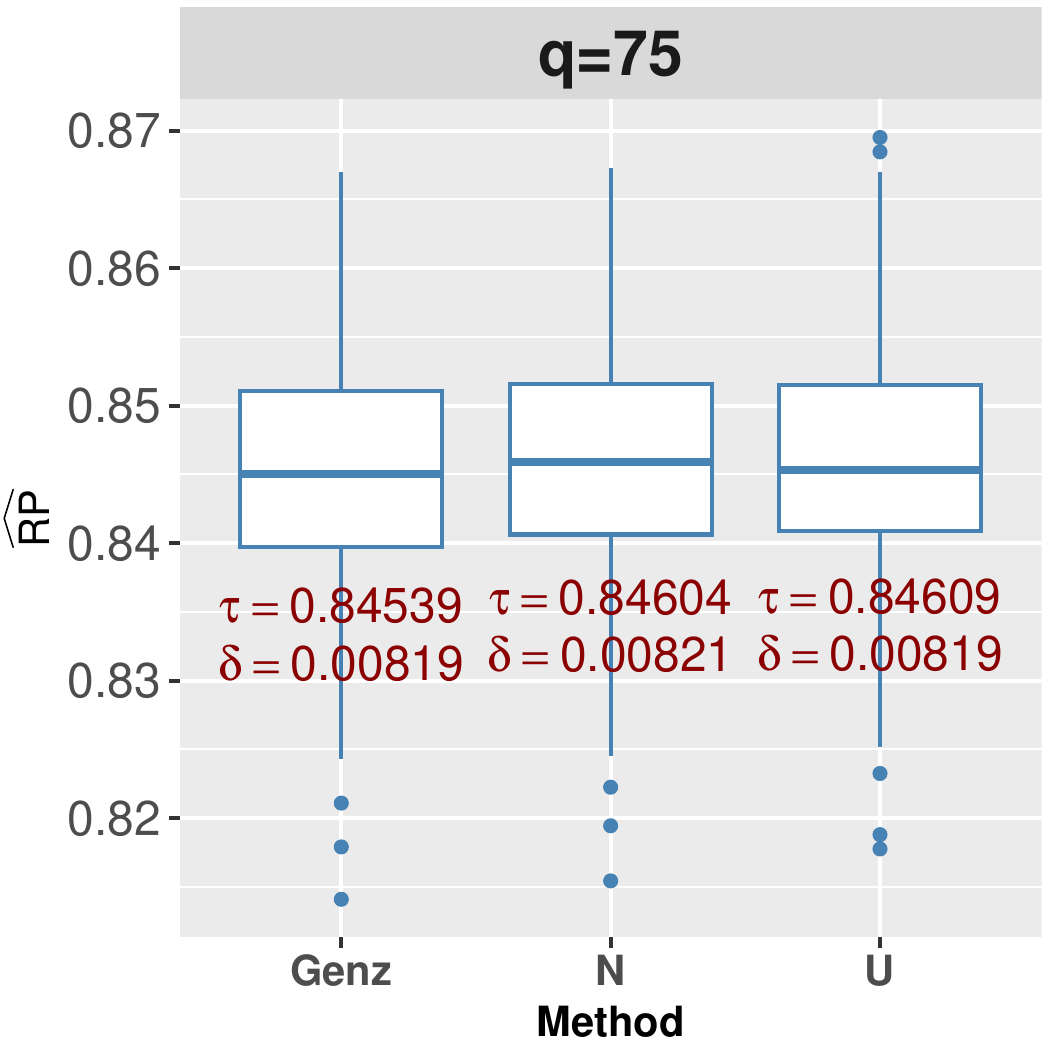}
\includegraphics[width=70mm, height=55mm]{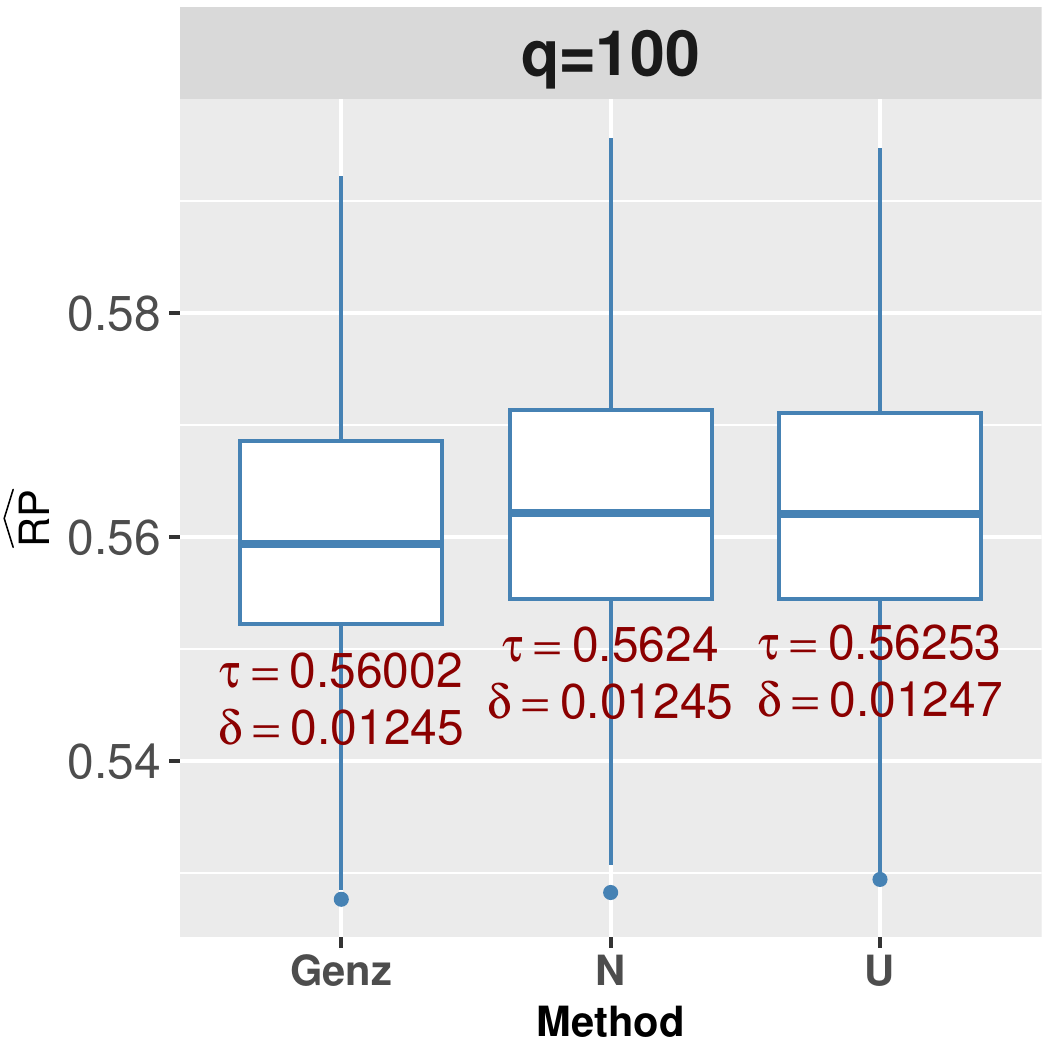}\\
\caption{Boxplot of $\widehat{{\text{RP}}}$ when pattern of eigenvalues, associate with the covariance matrix of ${\cal{N}}_{500}(\boldsymbol{0},\Sigma)$, follows the second (broken) scenario. Quantities $\tau$ and $\delta$ are, respectively, the mean and SE of $\widehat{{\text{RP}}}$ based on $N=500$ runs.}
\label{fig3}
\end{figure*}
\section{Comparison study}\label{comparison}
This section has two parts. In the first part we approximate the RP and the second part is devoted to approximating OP. Results obtained in both parts are based on simulated covariance matrix $\Sigma$, of a zero-mean $p$-dimensional Gaussian distribution. 
\subsection{Approximating RP}
We devote this part to a brief discussion of the proposed method's performance. To this end, we compare performance of the proposed estimator with the method of \cite{10.1007/978-3-319-33507-0_13}, denoted herein as ``Genz'', within a simulation study. The proposed estimator of RP is evaluated by following the Algorithm \ref{RP} for SE=0.001 in two cases including $q$ is known, denoted by ``N'', and $q$ is not known, denoted by ``U''. Estimator ``Genz'' is derived using \verb+R+ package \verb+mvtnorm+ that is available at CRAN (comprehensive R archive network). All three estimators ``Genz'', ``N'', and ``U'' will be run for $N=500$ simulated $\Sigma$ associated with $p=100$- and $p=500$-dimensional zero-mean Gaussian distributions under the second scenario ({\it{broken}}) for different values of $q$. The results of simulation are shown in Figure \ref{fig2} (for $p=100$) and Figure \ref{fig3} (for $p=500$). We further note that the characteristics of the machine’s CPU is Intel(R) Core(TM) i7-7500U CPU 2.90 GHz and memory (RAM) is 8.0 GB. Comparing the boxplot of estimators ``U'', ``N'', and ``Genz'', we conclude that proposed estimators ``U'' and ``N'' work well.
The computational time for implementing ``U'' and ``N'' depends on quantities $q$, $\boldsymbol{a}$, and $\boldsymbol{b}$. However, for $p=100$ (with $q=30$) and $p=500$ (with $q=125$), it takes on the average 4 and 23 seconds, respectively. Not surprisingly, the computational time for evaluating $\widehat{{\text{RP}}}$ using ``Genz'' is significantly lessened. This is natural since package \verb+mvtnorm+ calls the \verb+FORTRAN+ routines. This is while our proposed method has been coded in \verb+R+  \cite{rteam} without calling any routine.
\subsection{Approximating OP} 
In this part, we compare three estimators for evaluating the centered OP when $\Sigma$ is equicorrelated, that is $\Sigma=\{\sigma_{ij}\}=\sigma$ for $i\neq j=1,2,\cdots,p$. Herein, the candidates are shown with abbreviations: Botev for estimator given in \cite{botev2017normal}, Genz for estimator given in \cite{10.1007/978-3-319-33507-0_13}, Proposed for estimator proposed in this work. On coming to the computation estimators, we suppose $\sigma=\{0.5, 0.9\}$ and $p=\{50,100,200,500,1000,2000,3000\}$. The results of this study are shown Table \ref{tab1}. As it is seen, ``Proposed'' works well in terms of both accuracy and time (in second) of computation. The dashed line in this table indicates that estimator ``Genz'' cannot be applied since it just works for $p\leq1000$.
\begin{landscape}
\begin{table}[!h]
\caption{Comparison between centered $\widehat{{\text{OP}}}$ under the forth scenario.} 
\centering{
\begin{tabular}{lllccccccclcc}
\hline
\multirow{3}{*}{} &&\multicolumn{3}{c}{Botev} &&\multicolumn{3}{c}{Genz}&&\multicolumn{3}{c}{Proposed}  \\
\cline{3-5}\cline{7-9}\cline{11-13}
$\sigma$&$p$&time&error&$\widehat{{\text{OP}}}$&&time&error&$\widehat{{\text{OP}}}$&&time&error&$\widehat{{\text{OP}}}$\\
\hline
\multirow{7}{*}{$0.50$}&50   &0.36& $9\times10^{-5}$  & 0.01488&& 0.22 &$16\times10^{-5}$&0.01487 && 0.06 & $10\times10^{-4} $& 0.01526\\
                       &100  &0.88& $9\times10^{-5}$  & 0.01041&& 0.48 &$21\times10^{-5}$&0.01039 && 0.11 & $80\times10^{-5} $& 0.00950\\
                       &200  &2.52& $4\times10^{-5}$  & 0.00428&& 1.25 &$40\times10^{-5}$&0.00430 && 0.17 & $12\times10^{-4}$& 0.00428\\
                       &500  &14  & $2\times10^{-5}$  & 0.00199&& 5.05 &$10\times10^{-5}$&0.00110 && 0.97 & $20\times10^{-5} $& 0.00094\\
                       &1000 &38  & $1\times10^{-5}$  & 0.00102&& 18.3 &$18\times10^{-5}$&0.00104 && 8.82 & $20\times10^{-5} $& 0.00109\\
                       &2000 &178 & $5\times10^{-5}$  & 0.00041&& - - -  &- - -              &- - -    && 17& $17\times10^{-5}$& 0.00056\\
                       &3000 &436& $4\times10^{-5}$  & 0.00033&& - - -  &- - -              &- - -    && 146  & $80\times10^{-6} $& 0.00012\\
\cline{1-13}
\multirow{7}{*}{$0.90$}&50   &0.28 &$13\times10^{-4}$ & 0.21567&& 0.22 &$70\times10^{-5} $&0.21742 && 0.06 & $11\times10^{-4} $& 0.21807\\
                       &100  &0.87 &$13\times10^{-4}$ & 0.21324&& 0.50 &$80\times10^{-5} $&0.20960 && 2.10 & $80\times10^{-5} $&  0.21027\\
                       &200  &2.45 &$14\times10^{-4}$ & 0.17355&& 1.26 &$10\times10^{-4} $&0.17263 && 3.48 & $11\times10^{-4}$&  0.17437\\
                       &500  &14 &$13\times10^{-4}$ & 0.14652&& 5.08 &$14\times10^{-4}$&0.14683 && 9.55 & $11\times10^{-4} $& 0.14831\\
                       &1000 &39   &$13\times10^{-4}$ & 0.13905&& 17.6 &$12\times10^{-4}$&0.13973 && 25   & $12\times10^{-4} $& 0.13934\\
                       &2000 &181  &$12\times10^{-4}$ & 0.12453&& - - -  &- - -              &- - -     && 82   & $11\times10^{-4}$&  0.12352\\
                       &3000 &444 &$12\times10^{-4}$ & 0.12110&& - - -  &- - -              & - - -    && 180   & $12\times10^{-4} $& 0.12268\\
\cline{2-10}
\hline
\end{tabular}}
\label{tab1}
\end{table}
\end{landscape}
\section{Discussion}\label{discussion}
Estimator $\widehat{{\text{RP}}}$ in (\ref{prob2}) indeed works for a wide range of mixing distributions including, but not limited to, gamma (denoted by ${\cal{G}}(\nu/2,\nu/2)$), generalized inverse Gaussian (denoted by ${\cal{GIG}}(\psi>0,\chi>0,\xi\in \mathbb{R})$) \citep{barndorff1978hyperbolic,johnson1994continuous}, and polynomially tilted positive stable (denoted by $PT(\alpha,p/2)$) \citep{devroye2009random} as shown in Table \ref{tab2}. The GSM models thereof are, respectively, Student’s $t$ ($t_{\nu}$) with $\nu\geq 1$ degrees of freedom \citep{kan2017moments}, generalized hyperbolic (GH) \citep{barndorff1978hyperbolic}, and exponential power (EP) \citep{gomez1998multivariate} as represented in Table \ref{tab2}. The proof of the fact that each $p$-dimensional EP distribution can be represented as a GSM model for which $PT(\alpha,p/2)$ plays the role of mixing distribution is given in Appendix \ref{app-EP}. Since the GSM models listed in Table \ref{tab3} are heavy-tailed, naturally computing the pertinent $\widehat{{\text{RP}}}$ takes a longer time than that of the Gaussian model. We avoid to show the results of simulation for space savings. 
\par The practical problem is how to find the true value of $q$. The policy in this work for finding $\hat{q}_{pr}$ is based on four scenarios assumed for the pattern of the eigenvalues. We acknowledge that eigenvalues may behave quite differently in practice. However, our proposed method works well for finding $\hat{q}_{pr}$  if the pattern of eigenvalues follows one of for scenarios discussed earlier. Table \ref{tab3} shows the frequency distribution of $\hat{q}_{pr}$ when computing $\widehat{{\text{RP}}}$ in Figure \ref{fig2}. As it is seen, $\hat{q}_{pr}$ works efficiently in finding true $q$. Our proposed method works well even if the number of common factors is large. For example, during the second part of simulation for evaluating $\widehat{{\text{OP}}}$, as shown in Table \ref{tab1}, Algorithm \ref{optimalq} suggests $\hat{q}_{pr}$ to be 532 (for $p=3000$ and $\sigma=0.50$) and 186 (for $p=1000$ and $\sigma=0.50$). We note that if  $\hat{q}_{pr}\leq 3$, then the proposed $\widehat{{\text{RP}}}$ in (\ref{prob3}) approximates RP quickly based on a $k$-point Gauss-Legendre rule (for $k=15$) when integrand in (\ref{prob3}) is computed at a grid consists of $k^{\hat{q}_{pr}}$ points on hypercube $\mathbb{R}^{\hat{q}_{pr}}$.
\begin{table}[!h]
\caption{Frequency distribution of $\hat{q}_{pr}$ associated with the second scenario.} 
\centering
\begin{tabular}{ccccccccccccc}
\hline
\multirow{3}{*}{}&& \multicolumn{8}{c}{$\hat{q}_{pr}$} \\
\cline{3-10}
&&10&11&15&16&20&21&30&31&sum\\
\hline
\multirow{4}{*}{$q$}&10&495&5 &0   & 0 &0   &0&0   &0 &500 \\
                               &15&0   &0 &494&6  &0   &0&0   &0 &500\\
                               &20&0   &0 &0   &0  &495&5&0   &0 &500 \\
                               &30&0   &0 &0   &0  &0   &0&485&15&500\\
\cline{2-11}
\hline
\end{tabular}
\label{tab3}
\end{table}
\par 
The key point in using the Monte Carlo approximation is that it may become 10 times slower if one more decimal place of accuracy is desired. Compared to the well-known Monte Carlo method introduced by \cite{genz1992numerical} for computing RP, our proposed method is much faster even if $q \rightarrow \hat{q}_{max}$. For instance, letting SE=0.001 and $p=100$, then our simulation suggests  that $\hat{q}_{max}=86$. In such case, based on the average of 100 evaluations of RP, the method of \cite{genz1992numerical} takes 48.50 seconds while our proposed method takes 5.30 seconds for the same SE. It is worth to note that ``SE'' in this work does not mean the ``error'' of approximation, but similar to the method of \cite{genz1992numerical}, it is the half-width of the empirical $100(1-\gamma)\%$ confidence interval for which $\gamma=0.95$ by default. 
\par As the last but not the least, we run the EM algorithm without any sample evidence. Alternatively, one may simulate sample evidence from the given GSM model and then estimate $L$ and $D$ by following the method given in Appendix \ref{app2}. However, naturally this method takes longer time especially when $p$ is large since an accurate estimation of $L$ and $D$ is possible if simulated realizations are large and hence the EM algorithm takes a long time before it converges. Our investigations show that if $p=1000$, then for a realization of size $2\times 10^{4}$, estimating $L$ and $D$ takes about 10 seconds. 
\vspace{.5cm}
\begin{table}[h]
\centering 
\caption{Examples of the mixing distributions.}
\begin{tabular}{ccccc} 
\hline 
$\boldsymbol{\theta}^{\top}$&PDF of $G$&$\eta(g)$ & $E\bigl[\eta(G)\bigr]$&mixing distribution\\
\hline 
 $\nu$&$\bigl(\frac{\nu}{2}\bigr)^{\frac{\nu}{2}}g^{\nu/2-1} \exp\{-\nu g/2\}$&$g$& 1&  ${\cal{G}}(\nu/2,\nu/2)$\\   
 $(\psi,\chi,\xi)$&
$\bigl(\frac{\psi}{\chi}\bigr)^{\frac{\xi}{2}}
\frac{g^{\xi-1}}{2{{K}}_{\xi}(\sqrt{\psi \chi})}\exp\bigl\{-\frac{\psi g+\chi/g}{2}\bigr\}$
&$g^{-1}$& 
$\sqrt{\frac{\chi}{\psi}}\frac{{{K}}_{\xi+1}(\psi \chi)}{{{K}}_{\xi}(\psi \chi)}$
& ${\cal{GIG}}(\psi,\chi,\xi)$\\
 $\alpha$&                   has not close form&$2^{1-\frac{2}{\alpha}}g$& $\frac{(p-2) \Gamma\bigl(\frac{p-2}{\alpha} \bigr)}{2^{\frac{2}{\alpha}}\Gamma\bigl(\frac{p}{\alpha} \bigr)}.$& $PT(\alpha,p/2)$\\
\hline
\end{tabular}
\label{tab2}
\end{table}
\vspace{.5cm}
\begin{table}[h]
\centering 
\caption{The PDF of GSM models.}
\begin{tabular}{p{.9in} p{4.5in}} 
\hline 
GSM model& {\centering{PDF}}\\
\hline 
$t_{\nu}$&$
\frac{1}{(\nu \pi)^{\frac{p}{2}} \vert \Sigma\vert^{\frac{1}{2}}}
\frac{\Gamma\bigl(\frac{\nu+p}{2}\bigr)}{
\Gamma\bigl(\frac{\nu}{2}\bigr)}
\Bigl[1+\frac{(\boldsymbol{x}-\boldsymbol{\mu})^{\top}\Sigma^{-1}(\boldsymbol{x}-\boldsymbol{\mu})}{\nu}\Bigr]^{-\frac{\nu+p}{2}}$\\   
GH&
 $\frac{1}{(2\pi)^{\frac{p}{2}}\vert \Sigma\vert^{\frac{1}{2}}} \bigl(\frac{\psi}{\chi}\bigr)^{\frac{\xi}{2}}\frac{{\cal{K}}_{\xi-\frac{p}{2}}\bigl(\sqrt{\psi[\chi+(\boldsymbol{x}-\boldsymbol{\mu})^{\top}\Sigma^{-1}(\boldsymbol{x}-\boldsymbol{\mu})]}\bigr)}{{\cal{K}}_{\xi}(\sqrt{\psi \chi})}\Bigl[\frac{\chi+(\boldsymbol{x}-\boldsymbol{\mu})^{\top}\Sigma^{-1}(\boldsymbol{x}-\boldsymbol{\mu})}{\psi}\Bigr]^{\frac{\xi-p/2}{2}}$\\ 
EP&
$\frac{1}{(2\pi )^{\frac{p}{2}}\vert \Sigma \vert^{\frac{1}{2}}}\frac{\Gamma\bigl(1+\frac{p}{2}\bigr)}{ \Gamma\bigl(1+\frac{p}{\alpha}\bigr) }
 \exp\left\{-\Bigl[\frac{(\boldsymbol{x}-\boldsymbol{\mu})^{\top}\Sigma^{-1}(\boldsymbol{x}-\boldsymbol{\mu})}{2}\Bigr]^{\frac{\alpha}{2}}\right\}$\\
\hline
\end{tabular}
\label{tab3}
\end{table} 
\section{Conclusion}\label{conclusion}
We use the factor analysis (FA), as a well-known reduction dimension technique, to approximate the rectangular probability (RP) associated with the Gaussian scale mixture (GSM) model. The RP is approximated using the Monte Carlo method while the dimension of integration is reduced through the FA. The proposed estimator of RP needs the number $q$, of common factors to be known. In this work, we determine $q$ based on four scenarios assumed for the pattern of eigenvalues of covariance (or scale) matrix of the GSM model. Simulation study shows that the estimator of $q$ works well if eigenvalues follow the assumed pattern. Even if the eigenvalues do not follow the assumed pattern, results of simulation study show that the proposed method works, compared to two other well-known candidates, well when $q$ takes its largest possible value. Further investigations for evaluating the orthant probability related to the zero-mean Gaussian distribution (with equicorrelated covariance matrix) demonstrate that the proposed approach works well, especially in high-dimensional case. 
\\\\
 \begin{itemize}
\item Funding: This research received no funding.
\item Conflicts of Interest: The authors declare no conflict of interest.
\item Institutional Review Board Statement: Not applicable.
\item Informed Consent Statement: Not applicable.
\item Acknowledgments: The authors thank anonymous referees and the academic editor for their constructive and very useful comments and suggestions on an earlier manuscript which led to a
substantial improvement.
\end{itemize}
\appendix
\section{Parameter estimation}\label{app2}
We acknowledge that characteristics of the population including $\boldsymbol{\theta}$, $\Sigma$, and $\boldsymbol{\mu}$ are known. We would rather let $L$ (a $p\times q$ matrix of factor loadings) and $D={\text{ diag}}(d_{1}>0,d_{2}>0,\cdots,d_{p}>0)$ (covariance matrix of specific factors) to be unknown quantities that will be estimated using the EM algorithm \citep{dempster1977maximum} while it is assumed a large size, that is $n \rightarrow \infty$, of observed data $\underline{\boldsymbol{y}}=\{\boldsymbol{y}_{1},\boldsymbol{y}_{2},\cdots,\boldsymbol{y}_{n}\}$ is available. We further suppose that $q$ is known as $\hat{q}$ and the starting values of $L$ and $D$, denoted respectively by $L^{(0)}$ and $D^{(0)}$, are given as follows.
\begin{align}
L^{(0)}&= \sum_{k=1}^{\hat{q}}\sqrt{e_{(k)}}\boldsymbol{v}_{(k)},\label{L0}\\
D^{(0)}&= \Sigma-L^{(0)}{L^{(0)}}^{\top}.\label{d0}
\end{align} 
For two independent random vectors $\boldsymbol{U}\sim {\cal{N}}_{q}\bigl(\boldsymbol{0}, \boldsymbol{I}_q\bigr)$ and $\boldsymbol{Z}\sim {\cal{N}}_{p}(\boldsymbol{0}, D )$, let $\boldsymbol{X}$ in (\ref{multi-GSM-3}) to be expressed as  
\begin{align}\label{app-multi-GSM-3}
\boldsymbol{X}\mathop=\limits^d{L} \boldsymbol{U} + \boldsymbol{Z},
\end{align}
where $\Sigma=L {L}^{\top} + D$. For the the joint distribution of $\boldsymbol{U}$ and $\boldsymbol{Z}$, we can write 
\begin{align}\label{app-multi-GSM-4}
\Bigl(\begin{matrix}
\boldsymbol{Y}\\ \boldsymbol{U}
\end{matrix}\Bigr)\Big \vert G=g
\sim {\cal{N}}_{p+q}\biggl(\Bigl(\begin{matrix}
\boldsymbol{\mu}\\ \boldsymbol{0}
\end{matrix}\Bigr),
\frac{1}{\eta(g)}\Bigl(\begin{matrix}
L {L}^{\top} + D&{L}^{\top}\\
{L}& {\boldsymbol{I}_{q}}\\
\end{matrix}\Bigr)
\biggr).
\end{align}
In the EM algorithm framework, we consider $\boldsymbol{U}$ and $G$ in (\ref{app-multi-GSM-4}) as the vectors of latent variable. It follows from (\ref{app-multi-GSM-4}) that
\begin{align}\label{app-multi-GSM-5}
\boldsymbol{Y}\vert (\boldsymbol{U}=\boldsymbol{u}, G=g)&\sim {\cal{N}}_{p}\Bigl(\boldsymbol{\mu}+ L\boldsymbol{u} , \frac{D}{\eta(g)} \Bigr),\nonumber\\
\boldsymbol{U}\vert G=g &\sim {\cal{N}}_{q}\Bigl(\boldsymbol{0}, \frac{\boldsymbol{I}_{q}}{\eta(g)}\Bigr),\nonumber\\
G &\sim f_{p}(\cdot \vert \boldsymbol{\theta}).
\end{align}
The complete data log-likelihood $l_c(L,D)$, is
\begin{align}
l_c(L,D)=&\sum_{i=1}^{n} \log\Bigl\{f_{G}(g_{i}\vert \boldsymbol{\theta})\boldsymbol{\phi}_{q}\bigl[\boldsymbol{u}_{i} \big \vert \boldsymbol{0},\boldsymbol{I}_{q}/\eta(g_{i})\bigr]\boldsymbol{\phi}_{p}\bigl[y_{i} \big \vert \boldsymbol{\mu}+L \boldsymbol{u}_{i},D/\eta(g_{i}) \bigr]\Bigr\}\nonumber\\
=&\sum_{i=1}^{n}\Bigl\{ \log f_{G}(g_{i}\vert \boldsymbol{\theta})-\frac{q}{2} \log (2\pi)+\frac{q}{2}\log \eta(g_{i}) - \frac{\eta(g_{i})}{2}\boldsymbol{u}^{\top}_{i}\boldsymbol{u}_{i}\nonumber\\
&-\frac{p}{2} \log (2\pi)+\frac{p}{2}\log \eta(g_{i}) -\frac{1}{2}\log \vert D\vert\nonumber\\
&- \frac{\eta(g_{i})}{2} (\boldsymbol{y}_{i}-\boldsymbol{\mu}-L\boldsymbol{u}_{i})^{\top}D^{-1}(\boldsymbol{y}_{i}-\boldsymbol{\mu}-L\boldsymbol{u}_{i}) \Bigr\},
\end{align}
where $\boldsymbol{\phi}_{p}\bigl(\cdot \vert \boldsymbol{\mu},{\Sigma}\bigr)$ denotes the PDF of a $p$-dimensional Gaussian distribution with mean $\boldsymbol{\mu}$ and covariance matrix ${\Sigma}$. In order to complete the E-step of the EM algorithm, we need to compute the conditional expectation of complete-data log-likelihood function
$Q\bigl(L,D\big\vert L^{(t)},D^{(t)}\bigr)= E\bigl(l_c(L,D)\big\vert \underline{\boldsymbol{y}},L^{(t)},D^{(t)}\bigr)$. The E-step is complete by computing \cite{mclachlan2007extension,andrews2011mixtures}:
\begin{align}
\boldsymbol{E}^{(t)}_{1i}&=E\bigl[\eta(G_{i})\boldsymbol{U}_{i}\big\vert\boldsymbol{y}_i, L^{(t)},D^{(t)}\bigr]=\bar{g}_{i}\boldsymbol{\beta}(\boldsymbol{y}_{i}-\boldsymbol{\mu}) ,\label{e1}\\
\boldsymbol{E}^{(t)}_{2i}&=E\bigl[\eta(G_{i})\boldsymbol{U}_{i}\boldsymbol{U}^{\top}_{i}\big \vert \boldsymbol{y}_i, L^{(t)},D^{(t)}\bigr]=\boldsymbol{I}_{q}-\boldsymbol{\beta}L+\bar{g}_{i}\boldsymbol{\beta}(\boldsymbol{y}_{i}-\boldsymbol{\mu})(\boldsymbol{y}_{i}-\boldsymbol{\mu})^{\top}\boldsymbol{\beta}^{\top},\label{e2}
\end{align}
where $\bar{g}_{i}=E[\eta(G)\vert \boldsymbol{y}_{i}]$ and $\boldsymbol{\beta}=L^{\top}(L L^{\top}+D)^{-1}$.
Two steps of the EM algorithm are given by the following.
\begin{itemize}
\item {\bf{E-step}}: At $(t+1)$-th iteration of the EM algorithm, we compute quantities $\boldsymbol{E}^{(t)}_{1i}$ and $\boldsymbol{E}^{(t)}_{2i}$ given in (\ref{e1}) and (\ref{e2}).
\item {\bf{M-step}}: At $(t+1)$-th iteration of the EM algorithm, we update $L^{(t)}$ and $D^{(t)}$ as \cite{mcnicholas2008parsimonious,andrews2011mixtures} :
\begin{align}
L^{(t+1)}=&S{\boldsymbol{\beta}^{(t)}}^{\top}\hat{\boldsymbol{\Theta}}^{-1},\label{lambda-hat}\\
D^{(t+1)}=&{\text{diag}}(S-L^{(t+1)}\boldsymbol{\beta}^{(t)}S),\label{d-hat}
\end{align}
where 
\begin{align}
\boldsymbol{\beta}^{(t)}=&{L^{(t)}}^{\top}\bigl[L^{(t)}{L^{(t)}}^{\top}+D^{(t)}\bigr]^{-1},\label{beta}\\
\hat{\boldsymbol{\Theta}}=&\boldsymbol{I}_{q}-{\boldsymbol{\beta}^{(t)}}L^{(t)}+{\boldsymbol{\beta}^{(t)}}S{\boldsymbol{\beta}^{(t)}}^{\top},\label{theta}\\ 
S=&\frac{1}{n}\sum_{i=1}^{n}\bar{g}_{i}(\boldsymbol{y}_{i}-\boldsymbol{\mu})(\boldsymbol{y}_{i}-\boldsymbol{\mu})^{\top}\label{S1},
\end{align}
where $S$ is the sample covariance matrix. While we implement the EM algorithm, we should take into account two following facts. First, since $n\rightarrow \infty$, then a simple argument shows that
\begin{align}\label{S2}
S=&\lim_{n \rightarrow \infty}\frac{1}{n}\sum_{i=1}^{n}\bar{g}_{i}(\boldsymbol{y}_{i}-\boldsymbol{\mu})(\boldsymbol{y}_{i}-\boldsymbol{\mu})^{\top}\nonumber\\
=&E\Bigl\{E\bigl[\eta(G) (\boldsymbol{Y}-\boldsymbol{\mu})(\boldsymbol{Y}-\boldsymbol{\mu})^{\top}\bigr]\Big \vert\boldsymbol{Y} \Bigr\} \nonumber\\
=&E[\eta(G)]\times E\bigl[(\boldsymbol{Y}-\boldsymbol{\mu})(\boldsymbol{Y}-\boldsymbol{\mu})^{\top}\bigr] \nonumber\\
=&E[\eta(G)]\times \Sigma.
\end{align}
Substituting right-hand side of (\ref{S2}) in place of $S$ in (\ref{lambda-hat}) and  (\ref{d-hat}), the M-step of the EM algorithm would be naturally independent of the sample evidence (observed data). Second, the quantity $(L^{(t)}{L^{(t)}}^{\top}+D^{(t)})$ in right-hand side of (\ref{beta}) can be replaced by $\Sigma$ that implies $\boldsymbol{\beta}^{(t)}={L^{(t)}}^{\top}\Sigma^{-1}$. Based on two arguments above, the M-step of the EM algorithm in (\ref{lambda-hat}) and (\ref{d-hat}) can be modified as follows.
\begin{align}
L^{(t+1)}=&E[\eta(G)]\times L^{(t)}\hat{\boldsymbol{\Theta}}^{-1},\label{L0-hat}\\
D^{(t+1)}=&E[\eta(G)]\times{\text{diag}}(\Sigma-L^{(t+1)}{L^{(t+1)}}^{\top}),\label{d0-hat}
\end{align}
where
\begin{align}
\hat{\boldsymbol{\Theta}}
=&\boldsymbol{I}_{q}+\bigl[E[\eta(G)]-1\bigr]\times {L^{(t)}}^{\top}\Sigma^{-1} {L}^{(t)} 
.\label{theta1}
\end{align}
\end{itemize}
Using the starting values (\ref{L0}) and (\ref{d0}), quantities $L^{(t+1)}$ and $D^{(t+1)}$ in (\ref{L0-hat}) and (\ref{d0-hat}) are evaluated alternatively until convergence occurs. Evidently, since right-hand sides of  (\ref{L0-hat}) and (\ref{d0-hat}) are independent of sample evidence, convergence for the EM algorithm occurs for $t=0$ (first iteration). This means
\begin{align*}
L=&E[\eta(G)]\times L^{(0)}\bigl(\boldsymbol{I}_{q}+\bigl[E[\eta(G)]-1\bigr]\times {L^{(0)}}^{\top}\Sigma^{-1} {L}^{(0)}\bigr)^{-1},\\
D=&E[\eta(G)]\times{\text{diag}}(\Sigma-LL^{\top}).
\end{align*}
\section{EP distribution}\label{app-EP}
The PDF of positive $\alpha$-stable distribution, denoted by $f_{P}(\cdot \vert \alpha)$, has not close form, but has an integral representation given by  \citep{devroye2009random}:
\begin{align} \label{pdfp}
f_{P}(u \vert \alpha)=\frac{1}{\pi}\int_{0}^{\pi}\exp\Bigl\{-u^{-\frac{\alpha}{2-\alpha}}A(r)\Bigr\}dr,
\end{align}
where  $0<\alpha\leq 2$ is tail index (thickness) parameter and 
\begin{align*}
A(r)=\frac{\Bigl\{\sin\bigl[ \bigl(\frac{\alpha}{2}\bigr)r\bigr]\Bigr\}^{\frac{\alpha}{2}}\Bigl\{\sin \Bigl[\bigl (1-\frac{\alpha}{2}\bigr) r\Bigr]\Bigr\}^{1-\frac{\alpha}{2}}}{\sin (r)}.
\end{align*} 
Fortunately, the Laplace transform associated with random variable $P$ has close form and  is given by \citep[pp. 20]{taqqu1994}:
\begin{align}\label{lap}
{\cal{L}}(\xi,\alpha)=E\bigl(\exp\{-\xi P\}\bigr)=\exp\bigl\{- \xi^{\frac{\alpha}{2}} \bigr\},\quad \xi >0.
\end{align}
Furthermore, by definition, we say random variable $T$ follows a polynomially tilted $\alpha$-stable distribution with tilting parameter $\beta>0$ and tail index $\alpha$, if the PDF of $T$ is given by  \citep{devroye2009random}:
\begin{align}\label{pdfpt}
f_{T}(t\vert\alpha,\beta)=\frac {\Gamma(1+\beta)t^{-\beta}}{\Gamma\bigl(1+2\frac{\beta}{\alpha} \bigr)}f_{P}(t\vert\alpha),\quad t>0,
\end{align}
where $f_{P}(\cdot\vert\alpha)$ is given in (\ref{pdfp}). We write $T\sim PT(\alpha,\beta)$ to indicate random variable $T$ follows a distribution with PDF (\ref{pdfpt}).
Let random vector $\boldsymbol{Y}^{\top}=(Y_1,\cdots,Y_p)$ follows an EP distribution with PDF \citep{gomez1998multivariate}:
\begin{align}\label{pdf-ep}
f_{\boldsymbol{Y}}(\boldsymbol{y} \vert \alpha, \boldsymbol{\mu}, {\Sigma})
&=\frac{2^{-\frac{p}{\alpha}}\Gamma\bigl(1+\frac{p}{2} \bigr)}{\pi^{\frac{p}{2}}\vert{\Sigma}\vert^{\frac{1}{2}}\Gamma\bigl(1+\frac{p}{\alpha} \bigr)}\exp\Bigl\{-\frac{1}{2}\Bigl[(\boldsymbol{y}-\boldsymbol{\mu})^{\top}{{\Sigma}^{}}^{-1}(\boldsymbol{y}-\boldsymbol{\mu})\Bigr]^{\frac{\alpha}{2}}\Bigr\},
\end{align}
where $0<\alpha\leq 2$ is the index of family tail thickness, $\boldsymbol{\mu}$ is the location vector, and $\Sigma$ is the scale parameter. It can be shown that 
\begin{align}\label{rep-ep1}
\boldsymbol{Y}\mathop=\limits^d \boldsymbol{\mu} +\frac{\boldsymbol{X}}{\sqrt{W}}, \quad W \perp \boldsymbol{X},
\end{align}
where $\boldsymbol{X}\sim {\cal{N}}_{p}(\boldsymbol{0},\Sigma)$ and $W=2^{1-\frac{2}{\alpha}}T$ in which $T\sim PT(\alpha,p/2)$.
%
It follows, for $r>0$, from \cite{devroye2009random} that
\begin{align}\label{w-moment}
E\bigl(W^{-r}\bigr)=2^{\frac{2r}{\alpha}-r}
E\bigl(T^{-r}\bigr)=\frac{2^{\frac{2r}{\alpha}-r}\Gamma\bigl(1+\frac{p}{2} \bigr)\Gamma\bigl(1+\frac{2r+p}{\alpha} \bigr)}{\Gamma\bigl(1+\frac{p}{\alpha} \bigr)\Gamma\bigl(1+r+\frac{p}{2} \bigr)}.
\end{align}

In order to prove (\ref{rep-ep1}), let $\boldsymbol{Z}\sim{\cal{N}}_{p}(\boldsymbol{0},\boldsymbol{I}_p)$ and define
 $\boldsymbol{Y}=T^{-\frac{1}{2}} 
{\Sigma}^{\frac{1}{2}}\boldsymbol{Z} +\boldsymbol{\mu}$ 
where $T\sim {{PT}}(\alpha,p/2)$ and ${\Sigma}^{\frac{1}{2}}$ is the Cholesky decomposition of $\Sigma$. Based on (\ref{rep-ep1}), we can write
\begin{align}\label{fy}
f_{\boldsymbol{Y}}(\boldsymbol{y} \vert \alpha, \boldsymbol{\mu}, {\Sigma})
=&\int_{0}^{\infty} (2\pi)^{-\frac{p}{2}}t^{\frac{p}{2}}\vert\Sigma\vert^{-\frac{1}{2}}\exp\Bigl\{-\frac{t}{2}(\boldsymbol{y}-\boldsymbol{\mu})^{\top}{{\Sigma}}^{-1}(\boldsymbol{y}-\boldsymbol{\mu})\Bigr\} f_{T}\bigl(t\big\vert\alpha,\frac{p}{2}\bigr) dt\nonumber\\
=&\frac{2^{-\frac{p}{2}}\Gamma\bigl(1+\frac{p}{2} \bigr)}{\pi^{\frac{p}{2}}\vert{\Sigma}\vert^{\frac{1}{2}}\Gamma\bigl(1+\frac{p}{\alpha} \bigr)}\int_{0}^{\infty} \exp\Bigl\{-\frac{t}{2}(\boldsymbol{y}-\boldsymbol{\mu})^{\top}{{\Sigma}}^{-1}(\boldsymbol{y}-\boldsymbol{\mu})\Bigr\} f_{P}\bigl(t\vert\alpha\bigr) dt.
\end{align}
The right-hand side of (\ref{fy}) is the Laplace transform of a positive $\alpha$-stable random variable. It follows from (\ref{lap}) that 
\begin{align}
f_{\boldsymbol{Y}}(\boldsymbol{y} \vert \alpha, \boldsymbol{\mu}, {\Sigma})
&=\frac{2^{-\frac{p}{2}}\Gamma\bigl(1+\frac{p}{2} \bigr)}{\pi^{\frac{p}{2}}\vert{\Sigma}\vert^{\frac{1}{2}}\Gamma\bigl(1+\frac{p}{\alpha} \bigr)}\exp\Bigl\{-\Bigl[\frac{(\boldsymbol{y}-\boldsymbol{\mu})^{\top}{{\Sigma}^{}}^{-1}(\boldsymbol{y}-\boldsymbol{\mu})}{2}\Bigr]^{\frac{\alpha}{2}}\Bigr\}.\nonumber
\end{align}
Using $\Sigma^{*}=2^{1-\frac{2}{\alpha}}{\Sigma}$, 
it is easy to see that $\boldsymbol{Y}\mathop=\limits^d\boldsymbol{\mu} +2^{\frac{1}{\alpha}-\frac{1}{2}}T^{-\frac{1}{2}}{\Sigma}^{\frac{1}{2}}\boldsymbol{Z}$ has PDF of the from 
\begin{align}
f_{\boldsymbol{Y}}(\boldsymbol{y} \vert \alpha, \boldsymbol{\mu}, {\Sigma})
&=\frac{2^{-\frac{p}{\alpha}}\Gamma\bigl(1+\frac{p}{2} \bigr)}{\pi^{\frac{p}{2}}\vert{\Sigma}\vert^{\frac{1}{2}}\Gamma\bigl(1+\frac{p}{\alpha} \bigr)}\exp\Bigl\{-\frac{1}{2}\Bigl[(\boldsymbol{y}-\boldsymbol{\mu})^{\top}{{\Sigma}^{}}^{-1}(\boldsymbol{y}-\boldsymbol{\mu})\Bigr]^{\frac{\alpha}{2}}\Bigr\}.\nonumber
\end{align}
\bibliographystyle{apalike}
\bibliography{ref0}

\end{document}